\documentclass[12pt]{article}

\usepackage[utf8]{inputenc} 
\usepackage[T1]{fontenc}

\usepackage{setspace}
\usepackage{makecell}
\usepackage[english]{babel}
\usepackage{csquotes}
\usepackage[backend=biber, style=numeric, sortcites, sorting=nyvt, hyperref, natbib, backref]{biblatex}
\usepackage{lmodern}
\usepackage{subcaption}
\usepackage{amsmath}
\usepackage{amsfonts}
\usepackage{amssymb}
\usepackage{mathtools}
\usepackage{graphicx}
\usepackage[table, dvipsnames]{xcolor}
\usepackage{tcolorbox}
\usepackage{multirow}
\usepackage{geometry}
\usepackage{soul}
\usepackage{wrapfig}
\usepackage{booktabs}
\usepackage{algorithm}
\usepackage{algorithmicx}
\usepackage{algpseudocode}
\usepackage{amsthm}
\usepackage{thmtools} 
\usepackage{todonotes}
\usepackage{mathrsfs}
\usepackage{physics}
\usepackage{bm}
\usepackage{etoolbox}

\usepackage[
  plainpages=false,
  pdfpagelabels,
  bookmarks=false,
  bookmarksopen=true,
  bookmarksnumbered=true,
  breaklinks=true,
  linktocpage,
  colorlinks=true,
  linkcolor=blue,
  urlcolor=blue,
  citecolor=red,
  anchorcolor=green,
  hyperindex=true
]{hyperref}

\usepackage[capitalize,noabbrev]{cleveref}

\newcommand{\OO}{\mathrm{O}}

\algtext*{EndWhile}
\algtext*{EndIf}
\algtext*{EndFor}

\usepackage[compact]{titlesec}
\titlespacing*{\section}    {0pt}{1.5ex}{1ex}
\titlespacing*{\subsection} {0pt}{1ex}{0.8ex}

\declaretheorem[
  name=Theorem,
  numberwithin=section,
  style=plain,
  refname={Theorem,Theorems},
  Refname={Theorem,Theorems}
]{theorem}
\crefname{theorem}{Theorem}{Theorems}
\Crefname{theorem}{Theorem}{Theorems}

\newcommand{\DeclareSharedTheorem}[4]{%
  \declaretheorem[
    name=#2,
    sibling=theorem,
    style=#4,
    refname={#2,#3},
    Refname={#2,#3}
  ]{#1}%
  \crefname{#1}{#2}{#3}%
  \Crefname{#1}{#2}{#3}%
}

\DeclareSharedTheorem{lemma}{Lemma}{Lemmas}{plain}
\DeclareSharedTheorem{fact}{Fact}{Facts}{plain}
\DeclareSharedTheorem{corollary}{Corollary}{Corollaries}{plain}
\DeclareSharedTheorem{claim}{Claim}{Claims}{plain}
\DeclareSharedTheorem{definition}{Definition}{Definitions}{definition}
\DeclareSharedTheorem{assumption}{Assumption}{Assumptions}{definition}
\DeclareSharedTheorem{problem}{Problem}{Problems}{definition}
\DeclareSharedTheorem{remark}{Remark}{Remarks}{definition}

\usepackage[mathlines]{lineno}

\newcommand*\linenomathpatch[1]{%
  \cspreto{#1}{\linenomath}%
  \cspreto{#1*}{\linenomath}%
  \csappto{end#1}{\endlinenomath}%
  \csappto{end#1*}{\endlinenomath}%
}
\newcommand*\linenomathpatchAMS[1]{%
  \cspreto{#1}{\linenomathAMS}%
  \cspreto{#1*}{\linenomathAMS}%
  \csappto{end#1}{\endlinenomath}%
  \csappto{end#1*}{\endlinenomath}%
}

\expandafter\ifx\linenomath\linenomathWithnumbers
  \let\linenomathAMS\linenomathWithnumbers
  \patchcmd\linenomathAMS{\advance\postdisplaypenalty\linenopenalty}{}{}{}
\else
  \let\linenomathAMS\linenomathNonumbers
\fi

\linenomathpatch{equation}
\linenomathpatchAMS{gather}
\linenomathpatchAMS{multline}
\linenomathpatchAMS{align}
\linenomathpatchAMS{alignat}
\linenomathpatchAMS{flalign}

\usepackage[shortlabels]{enumitem}
\setlist[itemize]{noitemsep,topsep=0pt}
\setlist[enumerate]{noitemsep,topsep=0pt}

\let\subparagraph\paragraph

\usepackage[showdeletions]{color-edits}  
\addauthor[Anonymous]{xxy}{brown!80!black}

\title{Efficiency of the Pairing Heap}
\author{Xiaoyang Xu\thanks{Department of Computer Science, University of California, Santa Barbara. Supported by NSF Grant CCF-2505099.} \and Robert E. Tarjan\thanks{Department of Computer Science, Princeton University.  Research partially supported by a gift from Microsoft.}}
\date{}

\begin{document}



\maketitle
\begin{abstract}



The \emph{pairing heap}~\cite{pairing1986} is a ``self-adjusting'' implementation of a heap (priority queue) that is widely used in practice for its simplicity and efficiency, but the exact amortized complexity of {\sc decrease-key} has remained open for four decades. 
We prove an amortized bound of $\OO(\log\log n)$ time per {\sc decrease-key}, $\OO(\log n)$ time per {\sc delete-min}, and $\OO(1)$ per {\sc insert}/{\sc meld}.
Thus, with regard to Fredman's lower bound~\cite{lowerbound1999}, the new upper bound is tight.

We obtain our result by applying the recent analysis by \citet{SinnamonT25} of multipass pairing heaps~\cite{pairing1986} to standard pairing heaps. The main novelty of our paper is to organize heap elements into groups.  The links internal to a group retain the local structure needed for the multipass analysis.  Links that violate this structure, including the relevant links created by the assembly pass, occur across group boundaries and are charged separately. This grouping lets us apply the multipass potential argument locally, while isolating the additional cost introduced by the assembly pass of standard pairing heaps.

\end{abstract}
\section{Introduction.}

A \emph{heap}, also known as a \emph{priority queue}, is an abstract data type that stores a set $S$ of items, each item having a key selected from a totally ordered set, and that supports the following operations~\cite{Tarjan1983}:

\begin{enumerate}
    \item $\textsc{make-heap}()$: Returns an empty heap $H$.
    \item $\textsc{insert}(H, x)$: Inserts item $x$ with predefined key into heap $H$, and returns a pointer $p$ to the location of $x$ in $H$.
    \item $\textsc{decrease-key}(H, p, k)$: Changes to $k$ the key of the item in heap $H$ indicated by pointer $p$.  Requires that $p$ indicate an item in $H$ having key at least as large as $k$.
    \item $\textsc{find-min}(H)$: Returns an item of smallest key in heap $H$.
    \item $\textsc{delete-min}(H)$: Deletes $\textsc{find-min}(H)$ from $H$ and returns it.

    \item[]\hspace*{-\leftmargin} If the heap also supports the following operation, it is a \emph{meldable heap}:
    \item $\textsc{meld}(H_1, H_2)$: Destructively unites item-disjoint heaps $H_1$ and $H_2$ into a single heap, and returns this heap.
\end{enumerate}

The heap is a fundamental data structure with many applications. 
Researchers have devoted considerable effort to identifying the most suitable heap implementations for specific problems and analyzing their complexities~\cite{ELMASRY2012206timefingering, sort2025, Dijkstra2024, SmoothInvention2018}. 
The Fibonacci heap~\cite{Fib1987} achieves optimal asymptotic amortized bounds for the heap operations\footnote{In this paper, unless explicitly mentioned otherwise, all time bounds are \emph{amortized}~\cite{Tarjan1985Amortized}.}.
Despite the optimality of Fibonacci heaps, their intricate structure motivated the search for simpler, self-adjusting alternatives.

The \emph{pairing heap} is a well-studied implementation of the meldable heap data structure. Since its invention in 1986~\cite{pairing1986}, its lightweight implementation and excellent practical performance have made it a popular choice in various libraries and empirical studies~\cite{alenex2014experiment, LibJheap, vitterscott1987experiment, libstdc++}.
Furthermore, the pairing heap and its variants possess useful beyond-worst-case properties, such as the \emph{working‑set property}~\cite{elmasry2006workingset, iacono2000constantinsertion},
which have enabled important beyond‑worst‑case applications~\cite{sort2025, SmoothHeaps2018}. 
These successes suggest that for highly structured operation sequences the pairing heap is optimum. Yet a tight bound for adversarial operation sequences has remained open.

The study of pairing heap worst-case efficiency primarily focuses on {\sc insert}/{\sc meld}, {\sc decrease-key}, and {\sc delete-min} operations.
The inventors conjectured that pairing heaps share the amortized optimality of Fibonacci heaps under any sequence of operations, specifically $\OO(1)$ per {\sc insert}, per {\sc meld}, and per {\sc decrease-key}, and $\OO(\log n)$ per {\sc delete-min}.  In support of the conjecture, the inventors proved an $\OO(\log n)$ bound on all operations.
Later, Iacono~\cite{iacono2000constantinsertion} tightened the bounds on {\sc insert} and {\sc meld} to $\OO(1)$ while retaining the $\OO(\log n)$ bound for {\sc decrease-key} and  {\sc delete-min}.  He left open the problem of obtaining a better bound for {\sc decrease-key}\footnote{In our discussion of the amortized efficiency, we assume {\sc insert} and {\sc meld} take $\OO(1)$ amortized time and {\sc delete-min} takes $\OO(\log n)$ amortized time, unless explicitly stated otherwise.}.

Fredman~\cite{lowerbound1999} disproved the conjecture that {\sc decrease-key} in pairing heaps takes $\OO(1)$ amortized time.  He obtained an $\Omega(\log\log n)$ lower bound for {\sc decrease-key} operations.  His lower bound applies not only to the original version of pairing heaps but to a large class of self-adjusting heaps.
Iacono and \"Ozkan~\cite{iacono2014tightlowerbounddecreasekey} later proved the same lower bound for an overlapping but different large class of self-adjusting heaps.  These lower bounds led to a modified question: Are there self-adjusting heaps that support {\sc decrease-key} in $\OO(\log\log n)$ time?

The answer to this question is yes.  The first positive answer was provided by Elmasry~\cite{AmrVariant}, who directly modified the implementation of {\sc decrease-key} in pairing heaps to support the desired time bound.
Subsequently, two other self-adjusting heap implementations, \emph{smooth heaps}~\cite{SmoothInvention2018} and \emph{slim heaps}~\cite{SlimInvention2021} were invented.  The slim heap differs from the pairing heap only in the implementation of {\sc delete-min}; the smooth heap differs from the slim heap in doing so-called ``stable'' links rather than standard links.  Both of these heaps support {\sc decrease-key} in $\OO(\log\log n)$ time, as proved fairly recently by Sinnamon and Tarjan~\cite{sinnamon2023SlimSmoothConference, SinnamonT25}.
Another notable part of Sinnamon and Tarjan's work is the extensibility of their method of analysis. It extends to give a nearly tight bound for {\sc decrease-key} of $\OO(\log\log n\log\log\log n)$~\cite{sinnamon2023MultipassConference, SinnamonT25} in \emph{multipass pairing heaps}, a closely related variant of pairing heaps proposed in the original paper on pairing heaps~\cite{pairing1986}.

Despite detailed analyses of these variants, standard pairing heaps still lack a tight bound. 
To precisely describe the bounds, we use $N$ to denote the maximum heap size over the sequence of heap operations, and $n$ to denote the heap size at the time of each operation, where $n$ yields potentially tighter bounds.
The most recent result, by Sinnamon~\cite{phd2022} yields an amortized complexity of $\OO(\sqrt{\log\log N}2^{\sqrt{2\log\log N}})$ for {\sc insert}, {\sc meld}, and {\sc decrease-key} operations while preserving the $\OO(\log n)$ bound on {\sc delete-min}.  This result is built on the framework of Pettie~\cite{Pettie2005BetterBound}, who obtained a bound of $\OO(4^{\sqrt{\log\log N}})$ for {\sc insert}, {\sc meld}, and {\sc decrease-key} operations.
Our work gives an amortized upper bound of $\OO(\log\log n)$ for {\sc decrease-key} operations, reduces the bound per {\sc insert} and per {\sc meld} operation to $\OO(1)$, and retains the $\OO(\log n)$ bound per {\sc delete-min}, which tightly matches the lower bound.
In addition, $n$ in our analysis can be tightened further to count only items that are eventually deleted; that is, items that are inserted but never deleted contribute only $\OO(1)$ per {\sc insert} and per {\sc decrease-key} to the overall time bound.

In a companion paper~\cite{purepairingheaps}, we prove that pure pairing heaps and lazy pairing heaps, two other variants of pairing heaps, have the same upper bounds for heap operations as multipass pairing heaps, namely $\OO(1)$ per {\sc insert} and per {\sc meld}, $\OO((\log\log n)\log\log\log n)$ for {\sc decrease-key}, and $\OO(\log n)$ per {\sc delete-min}.   

In this preliminary writing of our result, we fully describe our framework design philosophy and obtain a looser bound of $\OO((\log\log n)^2\log\log\log n)$ per {\sc decrease-key}, with $\OO(1)$ per {\sc insert} and $\OO(\log n)$ per {\sc delete-min}.
A more refined amortization analysis within this framework leads to the tight $\OO(\log \log n)$ bound.
Such techniques can also be applied to previous works of multipass, pure and lazy pairing heaps~\cite{SinnamonT25, purepairingheaps} to prune the additional $\log\log\log n$ factor in the upper bound.
We defer the proof of the tight bound to the full version of this paper.

The remainder of the paper is organized as follows. \Cref{sec:preliminaries} describes how pairing heaps work in detail, gives the terminology used throughout our analysis, and reviews analytic tools we use from prior work. \Cref{sec:group} introduces \emph{node groups}, the main new idea used in our analysis. \Cref{sec:assembly} studies the assembly pass of pairing heaps and develops the properties of this pass that we need for our group-based argument. \Cref{sec:pairing} analyzes what happens within each group by adapting the framework of Sinnamon and Tarjan~\cite{SinnamonT25} to the setting of standard pairing heaps. \Cref{sec:conclusion} concludes this proof. 
\section{Preliminaries.}

\label{sec:preliminaries}

\subsection{Algorithmic Description of the Pairing Heap.}

A pairing heap consists of a rooted, ordered tree whose nodes are the heap items.  Henceforth we shall speak of tree nodes rather than heap items.  The tree is min-heap-ordered by key: The key of any non-root node is at least as large as that of its parent.  Thus the root is a node of minimum key.  Access to the tree is via its root.

The primitives used to modify such trees are \emph{link} and \emph{cut}.  A link of two trees combines the trees into a single tree by making the root of smaller key the parent of the other root, breaking a tie arbitrarily.  The root of the new tree is the \emph{winner} of the link; its new child is the \emph{loser} of the link.  We denote by $xy$ a link of $x$ and $y$ won by $x$.  We use the term ``link'' not only for the operation of doing a link but also for the new parent-child edge resulting from the link.   The children of any node are ordered left-to-right in order by link time, latest leftmost: The loser of a link becomes the new leftmost child of the winner of the link.

A cut is the inverse of a link.  Given a non-root node $y$, a cut of $y$ breaks the link $xy$, producing two trees, one rooted at $y$ and containing all its descendants in the original tree, the other containing all the other nodes in the original tree.  Links and cuts preserve heap order and preserve sibling order by link time.

Links and cuts take $\OO(1)$ time worst-case if an appropriate pointer representation is used to represent trees.  One that suffices uses three pointers per node~\cite{pairing1986}: to the node's leftmost child, to its next (rightward) sibling, and to its previous (leftward) sibling, or to its parent if it is the leftmost child of its parent.  One can reduce the number of pointers per node to two~\cite{pairing1986}.

Pairing heaps do the heap operations as follows:

\begin{itemize}
    \item $\textsc{make-heap}()$: Return $H$ as a new, empty tree.
    \item $\textsc{find-min}(H)$: Return the root of $H$.
    \item $\textsc{meld}(H_1, H_2)$: Link the roots of $H_1$ and $H_2$ and return the resulting tree\footnote{When discussing {\sc meld} operations, we ignore the trivial cases in which at least one of the heaps is empty.}.
    \item $\textsc{insert}(H, x)$: Create a pointer $p$ to $x$, make $x$ into a one-node tree, meld this tree with $H$, and return $p$.
    \item $\textsc{decrease-key}(H, p, k)$: Change to $k$ the key of the node indicated by $p$.  If this node is not the root of $H$, cut it from its parent and link it with the root of $H$.
    \item $\textsc{delete-min}(H)$: Delete the root of $H$ and save it for returning.  This converts the list of children of the deleted root into a list of roots.  Link these roots by doing two passes through the list.  The first pass, the \emph{pairing pass}, links the roots on the list in adjacent pairs, the first with the second, the third with the fourth, and so on.  The winners of the links retain their position in the root list; the losers are deleted from the list.  The second pass, the \emph{assembly pass}, repeatedly links the two rightmost roots on the root list until only one root remains.  Again the winner of a link retains its position in the root list and the loser is deleted from the list.  After both passes, return the deleted root.
\end{itemize}

The running time of a pairing heap operation is at most a constant times one plus the number of links done during the operation.  We shall bound the total number of links done during an arbitrary sequence of heap operations that starts with no heaps. This bounds the total time of the operations, to within a constant factor plus $\OO(1)$ per operation.

\subsection{Terminology.}

In our analysis we shall assume that each {\sc meld} operation, including those done during {\sc insert} operations, unites two non-empty heaps.  Every other meld (and the corresponding heap operation) takes $\OO(1)$ time worst-case and does not affect any part of our analysis.  The number of such {\sc meld} operations is at most one less than the number of {\sc insert} operations, because each such {\sc meld} operation decreases the number of non-empty heaps by one, while the only operation that adds to the number of non-empty heaps is an {\sc insert} into an empty heap.

We use the following terminology from Sinnamon and Tarjan~\cite{SinnamonT25}.
Given a sequence of heap operations,
\begin{itemize}
\item A node is \emph{temporary} if it is eventually deleted, \emph{permanent} otherwise.

\item A link is a \emph{meld link} if it is done during a {\sc meld} operation (including a {\sc meld} done during an {\sc insert} (such a link is called an ``insertion link'' in~\cite{SinnamonT25})), a \emph{decrease-key link} if it is done during a
{\sc decrease-key}, a \emph{delete-min link} if it is done during a {\sc delete-min}.
A delete-min link is a \emph{pairing link} if it is done during a pairing pass, and assembly link if it is done during an assembly pass.

\item A delete-min link $vw$ is a \emph{left link} if $w$ precedes $v$ on the root list before the link, a \emph{right link} otherwise.
Meld links and decrease-key links are neither left nor right.

\item A link is a \emph{d-link} if it is cut by a {\sc delete-min}, a \emph{k-link} if it is cut by a {\sc decrease-key}, an \emph{f-link} if it is never cut.
(The f stands for ``final''.)

Because {\sc delete-min} operations only cut links by deleting the root, all winners of d-links must be temporary nodes.

\item A link is \emph{real} if it is a d-link lost by a temporary node, \emph{phantom} otherwise.

Since d-link winners are always temporary nodes, real link winners must be temporary nodes as well.

If link $vw$ in a heap is a real link,
we say $w$ is a real child of node $v$,
and $v$ is a real parent of node $w$.
\end{itemize}

Throughout our analysis, $n$ denotes the number of \emph{temporary} nodes currently in the heap—that is, the number of nodes currently present that are eventually deleted in the operation sequence under consideration. 
By ``$f(n)$ per operation/entity'', we mean the sum over the operation sequence of $f(n)$ evaluated immediately after each operation or the creation of each entity.

Since the number of meld links is at most one per {\sc insert},
and the number of decrease-key links is at most one per {\sc decrease-key}, we focus on bounding the number of delete-min links.
Since each pairing pass groups the nodes on the root list into pairs and does a pairing link between each pair, the number of pairing links is at least half the number of delete-min links~\cite{sinnamon2022simpler}.
Thus our goal is to bound the number of pairing links in a sequence of standard pairing heap operations.

We define $\lg n=\log_2\max\{n, 1\}$.  We adopt the convention that inside each big~$\OO$ is an implicit ``$+1$''.

\subsection{A Time-Shifting Lemma.}

In our analysis of pairing heaps, we charge quantities in certain events to corresponding past or future events.
For example, each k-link corresponds to a unique {\sc decrease-key} operation in the future; hence, the quantity 1 per k-link is at most 1 per {\sc decrease-key}.
However, when we charge ``$f(n)$ per k-link'', the value of $n$ is taken at the time just after the k-link is created;
whereas in a charge of ``$f(n)$ per {\sc decrease-key}'', the value of $n$ is taken just after the deletion of the k-link.
Since {\sc insert}, {\sc meld}, and {\sc delete-min} can change the size of a heap in the meantime, the quantity $f(n)$ shifts across time. Thus $f(n)$ upon the creation of a k-link can be larger than the value at the corresponding {\sc decrease-key}.
We refer to the changes in $f(n)$ between two time points as \emph{time-shifting} quantities.
Thus, the quantity $f(n)$ per {\sc decrease-key} might not be able to fully cover a charge of $f(n)$ to each k-link, but $f(n)$ per k-link can be bounded by $f(n)$ per decrease-key plus the total time-shifting decreases of $f(n)$ between each k-link creation and its corresponding {\sc decrease-key}.

\cref{thm:k-link-to-decrease-key-lemma-original} is a lemma on time-shifting quantities adapted from Lemma 6.1~\cite{SinnamonT25}.  Since its proof is similar to that of Lemma 6.1~\cite{SinnamonT25},
we defer its proof to Appendix~\ref{sec:potential}.

\begin{lemma}[Lemma 6.1~\cite{SinnamonT25}]
    \label{thm:k-link-to-decrease-key-lemma-original}
    The amount $\lg\lg n$ per k-link lost by a temporary node is at most $\lg\lg n$ per {\sc decrease-key} plus $3$ per {\sc delete-min}.
\end{lemma}

\subsection{The Lazy Multipass View.}

\begin{figure}[ht]
    \centering
    \includegraphics[width=\linewidth]{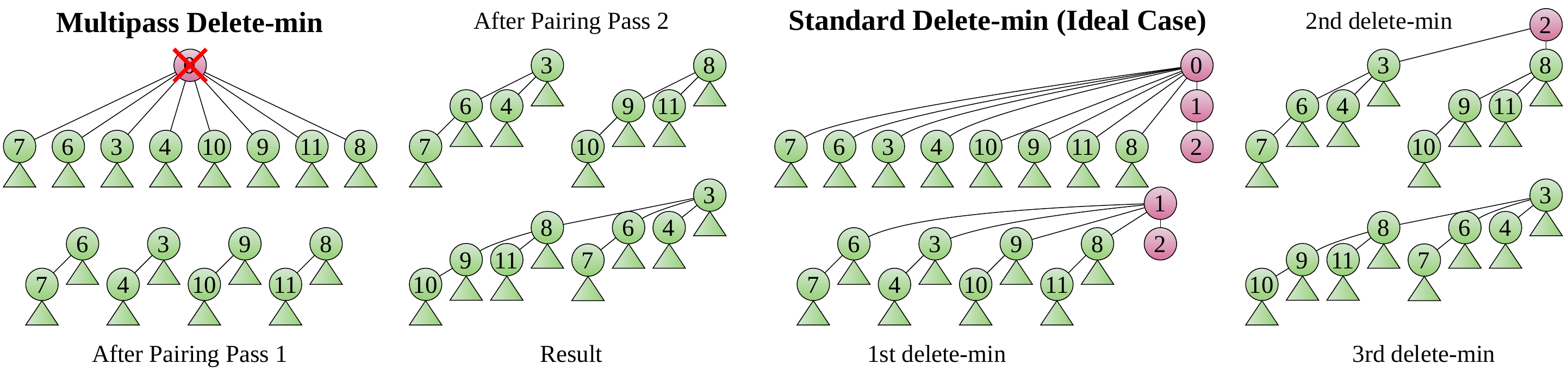}
    \caption{An ideal case of a standard pairing heap {\sc delete-min} versus a multipass {\sc delete-min}.}
    \label{fig:multipass-vs-standard}
\end{figure}

The \emph{multipass pairing heap} is a variant of the standard pairing heap that differs only in the way links are done during {\sc delete-min} operations.  There is no assembly pass; instead, pairing passes are repeated until only one root remains.   The high-level idea of our analysis of standard pairing heaps is to divide nodes into \emph{groups} in a way that makes the inner pairing process of a group much like the multipass pairing process.

We illustrate an ideal example of the {\sc delete-min} process in standard pairing heaps in \cref{fig:multipass-vs-standard}, and use a related multipass {\sc delete-min} process as a reference.
Upon the removal of node $0$ in the standard pairing heap, we put all green nodes into one group.  We view the pairing process within this green group as a lazy version of the multipass pairing process, because the pairings between the green nodes over the next few {\sc delete-min} operations eventually produce a structure similar to the one that a single multipass {\sc delete-min} pairing process would create.
Inside each group, our analysis is inspired by the existing multipass pairing heap analysis~\cite{SinnamonT25}.
\section{Node Groups.}
\label{sec:group}

Motivated by the ideal case illustrated in \cref{fig:multipass-vs-standard}, we assign nodes in standard pairing heaps to groups, in such a way that the pairing links between members of the same group behave like the pairing links in multipass pairing heaps~\cite{SinnamonT25}.  In this section we define and study properties of these groups.  We introduce node groups only as a tool for the analysis: They are not part of the algorithm implementation itself.

We shall formally define groups in a later part of this section. We first summarize the properties we need and make some observations that provide intuition about our choice of definition.

First, we observe that links won or lost by permanent nodes are relatively easy to analyze, because permanent nodes cannot win d-links. We focus on analyzing links associated with temporary nodes, so we require:
\begin{lemma}
\label{thm:temporary-has-group} During any {\sc delete-min} operation, all temporary nodes on the root list are in groups.
\end{lemma}

To obtain this property, as soon as a {\sc delete-min} operation deletes a node and promotes its child list as the new root list, we immediately assign groups to all ungrouped temporary nodes on the new root list.

\cref{fig:multipass-vs-standard} depicts the ideal structure that we aim to achieve within a group. We formalize the properties as:
\begin{lemma}
    \label{thm:group-property} During any pairing pass, if one member node of a group is on the root list, then
    \begin{enumerate}
        \item \label{item:group-together} all members of this group are on the root list;
        \item \label{item:group-order} the relative left-to-right order of the group members does not change over time;
        \item \label{item:group-continuous} the group members appear consecutively on the root list.
    \end{enumerate}
\end{lemma}

When assigning nodes to groups, we should avoid schemes that make future operations violate the above properties.
Although our algorithm does not know future operations, our analysis always chooses an arbitrary fixed sequence first, and the groups are tools only for analysis purposes; thus, our analysis may group nodes based on future operations.

Meld links, decrease-key links, and pairing links also exist in multipass pairing heaps.
If node $v$ consecutively wins such links over a sequence of nodes $w_1, w_2, \cdots$, then we would like to remove $w_1, \cdots$ from their current groups, and create a new group for these children.
If all assembly links are left assembly links, as depicted in \cref{fig:multipass-vs-standard}, then their order is preserved during the assembly pass.
We additionally request that the assembly links preserve the grouping information of the losers.
With these group assignment strategies, in the ideal case of \cref{fig:multipass-vs-standard}, the future pairing passes mimic the ``multipass'' pairing process over the same group, which enables the analysis adapted from the multipass pairing heap \cite{SinnamonT25}.

\begin{figure}[htbp]
    \centering
    \includegraphics[width=0.8\linewidth]{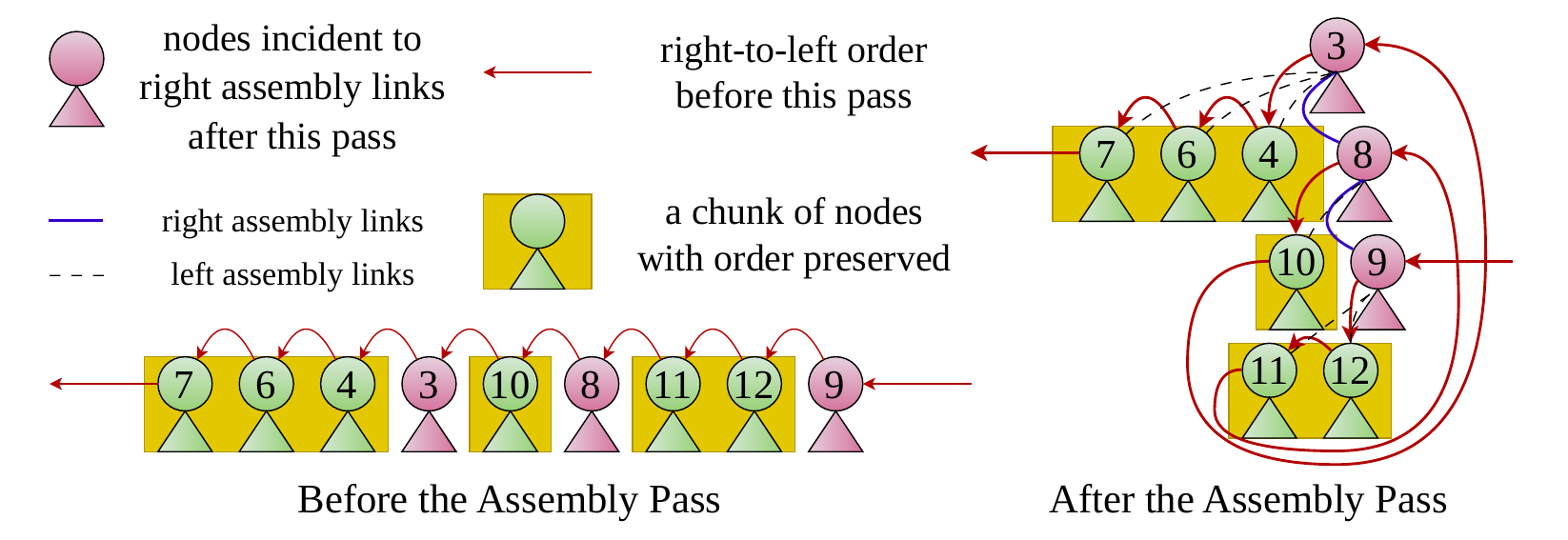}
    \caption{Right assembly links break the order of nodes.}
    \label{fig:right-assembly-group}
\end{figure}

In general instances, the above strategy includes flaws that violate \cref{thm:group-property}, given the potential presence of right assembly links.
An example is illustrated in \cref{fig:right-assembly-group}.
Still, if a node only loses left assembly links, then it can be placed in the same group as its left or right neighbor if they also only lose left assembly links.
Therefore, during the group assignment process, we should first identify the nodes that will win or lose right assembly links in the future (pink nodes in \cref{fig:right-assembly-group}).
Then, in each block between any two adjacent identified nodes (identified by yellow blocks in \cref{fig:right-assembly-group}), no nodes can participate in right assembly links; therefore, it is safe to make one group per block.

As \cref{fig:right-assembly-group} requires us to define groups related to the right assembly links, we discuss an additional property of right assembly links before we move on to the formal group definition.
In \cref{fig:right-assembly-group}, the two right assembly links create a path, with the root as the top end.
Such a path exists in general assembly pass processes:
During the assembly process, let $v_1$ be the rightmost node on the root list at the beginning of this assembly pass.
Recall that the assembly pass repeatedly links the two rightmost nodes.
If the next assembly link is a left assembly link, then $v_1$ will remain on the root list as the rightmost node; otherwise, the left neighbor of $v_1$, denoted as $v_2$, will win this right assembly link, and remain as the rightmost node while winning left assembly links, until it loses a right assembly link to another node $v_3$.
This happens all the way to the final unique root after this assembly pass, denoted as $v_k$.
Therefore, this assembly pass creates a path $v_kv_{k-1}\cdots v_2v_1$, where each link is a right assembly link, and we call this path a \emph{right assembly path}.
We may use $v_k\cdots v_1$ to denote a right assembly path or its subpath with nodes $v_k, \cdots, v_1$ in top-down order.

We now formally describe the assignment rules of groups.
During every {\sc delete-min} operation, just after the removal of the root node $u$, before the pairing pass, we assign each node $v$ on the root list to groups sequentially from right to left, according to the following rules:
\begin{enumerate}
    \item \label{item:rule-inherit} If $uv$ is an assembly link, then we do not change its group status. If $v$ is ungrouped before this link, $v$ remains ungrouped.
    \item \label{item:rule-create} If $uv$ is a non-assembly link, and one of the following happens, then we create a new group for $v$ to be assigned to:
    \begin{enumerate}
    \item \label{item:rule-chunk-rightmost}
    $v$ is the rightmost node on the root list.

    In the following cases, we use $\overline v$ to denote the right neighbor of $v$.
    \item \label{item:rule-chunk-assembly}
    $\overline v$ matches rule \ref{item:rule-inherit}.
    \item \label{item:rule-singleton-chain}
    $v$ later appears as a temporary node on the right assembly path without $v$ first losing a pairing link or a k-link.
    \item \label{item:rule-chunk-duplicate}
    $\overline v$ matches rule \ref{item:rule-singleton-chain}.
    \end{enumerate}
    \item \label{item:rule-chunk} In all other cases, assign $v$ to the group of its right neighbor $\overline v$.
\end{enumerate}
A node $v$ is removed from its group at the time of the following events:
\begin{enumerate}
    \item \label{item:removal-rule-root} $v$ has become the root of the heap just after a {\sc delete-min} operation;
    \item \label{item:removal-rule-pairing} $v$ loses a pairing link;
    \item \label{item:removal-rule-decrease-key} $v$ loses a k-link or f-link;
    \item \label{item:removal-rule-win-assembly} $v$ is a permanent node and $v$ wins an assembly link.
\end{enumerate}

Following the above group definitions, \cref{thm:temporary-has-group} and \cref{thm:group-property} are immediate through induction.
We defer the formal proof to \cref{sec:group-properties-supplementary}.

By \cref{thm:group-property}, only the leftmost or rightmost node of a group can do pairing links with nodes outside this group.
We say that a pairing link is an \emph{inner} link if both nodes of this link are not the leftmost or rightmost node of their group just before the pairing pass; otherwise, it is an \emph{outer} link.
An inner link implicitly requires both of its nodes to belong to the same group.
All links with ungrouped nodes are considered as outer links.
Inner links share similar properties with multipass pairing links, while we handle outer links differently.


\begin{lemma}
    \label{thm:num-outer-lemma}
    The number of outer links is at most the number of inner links plus 6 per group, plus 1 per {\sc insert}, plus 1 per {\sc decrease-key}.
\end{lemma}

\begin{proof}
    We first count the number of outer links lost by ungrouped nodes.
    For each ungrouped node $v$, we identify the event that removed this node from its group.
    Note that $v$ cannot be a child of a non-assembly link during the time interval from the group removal to losing this outer link.
    Thus, $v$ cannot be removed by rule~\ref{item:removal-rule-pairing}.
    Furthermore, just before the {\sc delete-min} operation in which $v$ loses this outer link, $v$ is the child of an assembly d-link.
    Thus, $v$ cannot be removed by rule~\ref{item:removal-rule-root} or rule~\ref{item:removal-rule-decrease-key}, as the first d-link $v$ loses after being removed by these two rules must be a non-assembly link.
    Therefore, $v$ can only be removed by rule~\ref{item:removal-rule-win-assembly}.
    The number of nodes triggering removal rule~\ref{item:removal-rule-win-assembly} is bounded by the number of links won by permanent nodes.
    For any link won by permanent nodes, it must either be a k-link or an f-link; hence, this number is bounded by 1 per {\sc decrease-key} plus 1 per {\sc insert}.

    We then bound the number of outer links lost by a specific group.
    As a group participates in at most 2 outer links per pass, the number of outer links performed in pairing passes that do at least 2 inner links is bounded by the number of inner links.
    During a pairing pass, if any group on the root list has at least 7 nodes, then at least 2 inner links are performed.
    The number of outer links that a group loses when it has at most 6 nodes is bounded by 6.
    Hence, the number of outer links lost by a group is bounded by the number of inner links of this group plus 6.

    Adding the above bounds gives Lemma~\ref{thm:num-outer-lemma}.
\end{proof}

As a pairing link must either be an outer link or an inner link, by \cref{thm:num-outer-lemma}, to bound the number of pairing links, we only need to bound the number of inner links and the number of groups.
We defer the bound on the number of inner links to \cref{sec:pairing}.
We first analyze the number of groups.

\begin{lemma}
    \label{thm:num-groups-lemma}
    In any sequence of heap operations, the total number of groups created is at most 1 per {\sc delete-min} plus 3 per temporary node on right assembly paths.
\end{lemma}

\begin{proof}
    All groups are created by assignment rule \ref{item:rule-create}.
    We count the number of groups formed by each case separately.
    In the context of a given group, we use $v$ to denote the node that the group is created for by rule \ref{item:rule-create}, $\overline v$ to denote the right neighbor of $v$, and $u$ to denote the removed node during the {\sc delete-min} subroutine.
    \begin{enumerate}
        \item If a group is created by rule \ref{item:rule-chunk-rightmost}, we charge it to the {\sc delete-min} subroutine that created this group.

        Each {\sc delete-min} operation is charged at most once in this case.
        \item If a group is created by rule \ref{item:rule-chunk-assembly},
        then $u$ must be on the right assembly path on the assembly pass in which link $u\overline v$ was formed.
        In this case, we charge this group to the appearance of node $u$ on the right assembly path.

        In the assembly pass in which $u\overline v$ is formed,
        $u\overline v$ must be the last assembly d-link won by node $u$.
        Therefore, each appearance of node $u$ on a right assembly path can contribute at most 1 to the number of groups created in this case.
        Furthermore, $u$ is temporary because it is removed during this {\sc delete-min}.
        Therefore, this case charges at most 1 per temporary node on the right assembly paths.
        \item If a group is created by rule \ref{item:rule-singleton-chain},
        then we charge this group to the next appearance of node $v$ on a right assembly path.

        We claim that every node $v$ on the right assembly path can be charged by at most one group in this case.
        If not, then there exist two groups of rule \ref{item:rule-singleton-chain} charging the same node $v$ on the same right assembly path; thus, the group of $v$ changed without $v$ first appearing on the right assembly path.
        However, this change in the group of $v$ does not match any of the group removal rules: removing by rule \ref{item:removal-rule-root} requires the node to be the root, thus appearing on the right assembly path; removing by rules \ref{item:removal-rule-pairing} and \ref{item:removal-rule-decrease-key} requires the node to use a pairing or k-link, which only happens after it appears next on the right assembly path because the group is assigned by rule \ref{item:rule-singleton-chain}; removing by rule \ref{item:removal-rule-win-assembly} requires the node to be permanent, which contradicts the temporary node requirement for assignment rule \ref{item:rule-singleton-chain}.
        
        Therefore, every node on the right assembly path can only be charged by its group.
        Furthermore, rule \ref{item:rule-singleton-chain} requires $v$ to be temporary.
        Thus, this case charges at most 1 per temporary node on the right assembly path.
        \item The number of nodes matching rule \ref{item:rule-chunk-duplicate} is at most the number of nodes matching rule \ref{item:rule-singleton-chain};
        thus, the number of rule \ref{item:rule-chunk-duplicate} groups is at most 1 per temporary node on the right assembly paths.
    \end{enumerate}

    Adding them up gives that the total number of groups is at most 1 per {\sc delete-min} plus 3 per temporary node on the right assembly paths.
\end{proof}

\section{Right Assembly Links.}

\label{sec:assembly}

\cref{thm:num-groups-lemma} suggests bounding the number of temporary nodes per right assembly path.
This is the primary goal of this section.

\subsection{Node Ranks.}

\label{sec:node-rank}

We assign each temporary node a rank, which is non-negative and starts at $0$.
In this section, we show the definition of node ranks, then prove that the total increase in node ranks is bounded.
In \cref{sec:node-rank-to-right-assembly}, we prove that most temporary nodes on the right assembly paths decreased their rank by at least 1.
As the total decrease in node ranks is at most the total increase in node ranks, the number of temporary nodes on right assembly paths is then bounded.

We adapt the node rank from \cite{SinnamonT25} to our work.
For each temporary node $v$, we define the following attributes, only as an analytical tool for the algorithm:
\begin{enumerate}
\item The size of $v$, denoted by $v.s$, is the number of descendants of $v$ that are connected to $v$ through paths of real links, including $v$ itself.
\item The mass of $v$, denoted by $v.m$, is defined separately in the following cases:
\begin{itemize}
\item If $v$ is a root in the middle of a {\sc delete-min}, then $v.m$ is defined as the sum of the sizes of temporary roots at and to the right of $v$.

\begin{itemize}
\item Just before $v$ loses a real right link $uv$, the mass of $v$ \emph{steps up} to match the mass of $u$ as a momentary exception.
\end{itemize}

\item If $v$ is a real child, then $v.m$ is defined as the sum of the sizes of real children at and to the right of $v$.

Equivalently, when $uv$ is a real link, the mass of $v$ equals its mass just after the removal of node $u$, which cuts link $uv$, before the corresponding pairing pass.

When $uv$ is a real link, the mass of $v$ further equals the size of $u$ just after the linkage of $uv$ minus 1.

\item If $v$ is a phantom child or a root not in the middle of a {\sc delete-min}, then $v.m = v.s$.
\end{itemize}
    
\item The rank of $v$, denoted by $v.r$, is $\lg\lg (v.m/v.s)$.
\end{enumerate}

Node ranks can change over time as links and cuts occur, with one exception: During the assembly pass of a {\sc delete-min}, all node ranks remain constant until the end of the assembly pass.
Informally, we aim to study every single change in node ranks outside the assembly pass, but we only study the aggregate effects of rank changes during the assembly pass.

The intuition behind the \emph{step-up} process is a two-step simulation of a right assembly link: 1) swap $u$ and $v$ on the root list; 2) link $uv$ as a left link.
Phase 2 of real right links changes node ranks similarly to real left links, and we study phase 1 of real right links separately.
The above definition of \emph{step-up} is a simplification of the swapping phase, by adding a reassessment of mass and rank only of the loser.

Recall that $\lg n$ is defined as $\log\max\{n, 1\}$; thus, node ranks cannot be negative, and we silently invoke this in the remainder of the paper.

With the above definition of node ranks, the node rank in standard pairing heaps has similar properties to its multipass variant.
As Lemmas~\ref{thm:decrease-key},~\ref{thm:insert-to-delete-min}, and \ref{thm:pairing-node-rank-increase} can have almost identical proofs to the corresponding results in multipass pairing heaps~\cite{SinnamonT25}, we defer their proofs.
Specifically, in Appendix~\ref{sec:fn-composite-rank}, we will prove more generalized bounds on node ranks and their related quantities, and the three lemmas below are immediate corollaries of Lemmas~\ref{thm:fn-decrease-key}, \ref{thm:fn-insert-to-delete-min}, and \ref{thm:fn-pairing-node-rank-increase}.

\begin{lemma}[Lemma 7.20 with $b = 0$~\cite{SinnamonT25}]
    \label{thm:decrease-key}
    A {\sc decrease-key} operation can only increase the rank of the loser node, by at most $\lg\lg n$.
\end{lemma}

\begin{lemma}[Lemma 7.21 with $b = 0$~\cite{SinnamonT25}]
    \label{thm:insert-to-delete-min}
    The sum of increases in the node rank caused by {\sc insert}/{\sc meld} is at most $\lg\lg n$ per {\sc decrease-key} plus $\lg\lg n + 3$ per {\sc delete-min}.
\end{lemma}

\begin{lemma}[Lemma 7.23 with $a = b = 0$~\cite{SinnamonT25}]
    \label{thm:pairing-node-rank-increase}
    The sum of increases in node ranks in a pairing pass is at most $2\lg n$.
\end{lemma}

We now bound the node rank increases in the assembly pass, which is unique to the standard pairing heaps.
Recall that node ranks during the assembly pass are considered frozen, and we only analyze the difference between the node ranks before and after the assembly pass.
Notice that losers of left links in a {\sc delete-min} operation cannot have their rank increased, and permanent nodes do not have ranks.
Therefore, to calculate the sum of node rank increases, we only need to calculate the increase in node ranks on the right assembly path.

The assembly path consists of maximal subpaths of real links separated by maximal subpaths of phantom links.
We call a maximal subpath of temporary nodes connected by real links on the assembly path a \emph{real subpath}.
If a temporary node on the right assembly path is not connected to any real right assembly links, then we also treat this temporary node as a singleton real subpath.
When we use $v_k\cdots v_1$ to denote a real subpath, $v_k$ denotes the root (topmost node), and $v_1$ denotes the leaf (bottommost node) of this subpath.
\cref{thm:assembly-node-rank-increase-lemma} analyzes the node rank increases for nodes on each real subpath, while \cref{thm:assembly-node-rank-increase} adds the bound for all real subpaths on all right assembly paths.
For clarity, given a real subpath $v_k\cdots v_1$ of the right assembly path, we use the unprimed variables $v_i.s, v_i.m, v_i.r$ to denote the size, mass, and rank of $v_i$ just before the assembly pass, while we use primed variables $v_i.s', v_i.m', v_i.r'$ to denote these quantities just after the assembly pass.

\begin{lemma}
    \label{thm:assembly-node-rank-increase-lemma}
    Among the nodes with rank increased during this assembly pass on a real subpath $v_k\cdots v_1$, the sum of their node ranks cannot exceed any of the following 2 quantities:
    \begin{enumerate}
    \item $\lg v_k.s'$;
    \item $\max(\lg v_k.s' - \lg v_1.m, 0) + \lg\lg n$.
    \end{enumerate}
\end{lemma}

\begin{proof}
    Consider a real subpath $v_k\cdots v_1$.
    Because $v_k\cdots v_1$ is a real subpath,
    $v_{i + 1}.s' > v_i.m'\geq v_i.s'$ for $1\leq i < k$, and $v_k.r' = 0$. For any integer $\tau$ with $1\leq \tau\leq k$, the sum of node ranks of $v_\tau, v_{\tau + 1}, \cdots, v_k$ after the assembly pass is at most
    \begin{equation*}
        \sum_{i = \tau}^k v_i.r' = \sum_{i = \tau}^{k - 1} \lg\lg(v_i.m'/v_i.s')\leq \sum_{i = \tau}^{k - 1} \lg(v_{i + 1}.s'/v_i.s')\leq \lg v_k.s' - \lg v_\tau.s'
    \end{equation*}

    Setting $\tau = 1$ gives that $\lg v_k.s' - \lg v_1.s'\leq \lg v_k.s'$ is an upper bound on the sum of ranks of all nodes in the real subpath $v_k\cdots v_1$, which is also an upper bound on the sum of increases in their ranks.
    This gives the first part of \cref{thm:assembly-node-rank-increase-lemma}.

    As $v_1.s' < v_2.s' < \cdots < v_k.s'$, there exists a threshold $\tau$ such that $v_i.s' < v_1.m$ when $1\leq i < \tau$
    and $v_i.s' \geq v_1.m$ when $i\geq \tau$.

    We claim that $v_i$ cannot have its rank increased during this assembly pass when $1\leq i < \tau - 1$.
    $v_1$ is at or to the right of $v_i$ on the root list just before the assembly pass; therefore, $v_1.m \leq v_i.m$.
    If $1\leq i < \tau - 1$, then $v_i.m' < v_{i + 1}.s' \leq v_1.m \leq v_i.m$,
    which means the mass of $v_i$ decreased during this assembly pass.
    As no node can have its size decreased during any process, this decrease in the mass of $v_i$ implies that the rank of $v_i$ cannot increase.

    If $v_k.s' < v_1.m$, then $\tau = k + 1$.
    Thus, no node can have its rank increased, which matches the second part of \cref{thm:assembly-node-rank-increase-lemma}.

    In the case $v_k.s' \geq v_1.m$, the rank of $v_{\tau - 1}$ is increased by at most $\lg\lg n$, if $v_{\tau-1}$ exists.
    Because $v_\tau.s' \geq v_1.m$,
    the sum of ranks for all nodes in $\{v_i\}_{i = \tau}^k$ is at most $\lg v_k.s' - \lg v_\tau.s'\leq \lg v_k.s' - \lg v_1.m$,
    which is the upper bound on the sum of node rank increases in $\{v_i\}_{i = \tau}^k$.
    Hence, the second part of \cref{thm:assembly-node-rank-increase-lemma} holds.
\end{proof}

\begin{lemma}
    \label{thm:assembly-node-rank-increase}
    The sum of increases in node ranks during the assembly pass is at most $\lg\lg n$ per {\sc decrease-key} plus $\lg n + 3$ per {\sc delete-min}.
\end{lemma}

\begin{proof}
    In an assembly pass, denote $u_0, \cdots, u_k$ as the roots of all real subpaths on the right assembly path, from bottom to top, and $w_0, \cdots, w_k$ as their leaves.
    Note that $k$ is at most the number of k-links on the right assembly path.

    By \cref{thm:assembly-node-rank-increase-lemma}, the sum of rank increases on the real subpath rooted at $u_0$ is at most $\lg u_0.s'$; the sum of rank increases on the real subpath rooted at $u_i$ is at most $\max(\lg u_i.s' - \lg w_i.m, 0) + \lg\lg n$ for the real subpath rooted at $u_i$ when $i\geq 1$.
    For all nodes to the left of $w_i$ on the root list before the assembly pass, after the assembly pass, they are either children of $w_i$ via left assembly links, or not descendants of $w_i$.
    Because $u_0, u_1, \cdots, u_{i - 1}$ are descendants of $w_i$ on the right assembly path, and right assembly paths are connected by right links, $u_0, \cdots, u_{i - 1}$ are to the right of $u_i$ before the assembly pass; therefore, no node to the left of $w_i$ before the assembly pass can be a descendant of $u_0, \cdots, u_{i - 1}$, which guarantees $w_i.m\geq \max_{j = 0}^{i - 1}u_j.s'$.
    Therefore, the sum of rank increases on the entire right assembly path is at most
    \begin{equation*}
        \lg u_0.s' + \sum_{i = 1}^k\left(\max(\lg u_i.s' - \lg w_i.m, 0) + \lg\lg n\right)\leq k\lg\lg n + \max_{i = 0}^k \lg u_i.s'
    \end{equation*}

    As $u_0, \cdots, u_{k - 1}$ are temporary nodes that lose phantom links,  $k$ is at most the number of k-links lost by temporary nodes on the current right assembly path.
    Hence, summing the above term over all {\sc delete-min}s is at most $\lg\lg n$ per k-link lost by temporary nodes plus $\lg n$ per {\sc delete-min}.
    By \cref{thm:k-link-to-decrease-key-lemma-original}, this bound is at most $\lg\lg n$ per {\sc decrease-key} plus $\lg n + 3$ per {\sc delete-min},
    which gives \cref{thm:assembly-node-rank-increase}.
\end{proof}

\begin{lemma}
    \label{thm:node-rank-increase-decrease}
    During any sequence of heap operations:
    \begin{enumerate}
    \item  the sum of node rank increases is at most $3\lg\lg n$ per {\sc decrease-key} plus $4\lg n + 6$ per {\sc delete-min};
    \item this is also an upper bound on the sum of decreases.
    \end{enumerate}
\end{lemma}

\begin{proof}
    Combine Lemmas~\ref{thm:decrease-key},~\ref{thm:insert-to-delete-min},~\ref{thm:pairing-node-rank-increase} with \cref{thm:assembly-node-rank-increase}.
\end{proof}

\subsection{Bounding Right Assembly Links with Node Ranks.}

\label{sec:node-rank-to-right-assembly}

In this section, we bound the number of nodes on the right assembly paths using node ranks from \cref{sec:node-rank}.
We aim to establish a lower bound on the total decrease in node ranks of assembly passes that is proportional to the number of temporary nodes on the right assembly paths.

The proof idea of \cref{thm:assembly-node-rank-increase-lemma} and \cref{thm:assembly-node-rank-increase} inspired us to split the nodes on a real subpath $v_k\cdots v_1$ into two parts: the node sizes on the upper part are large enough such that their sums telescope, so that we lower bound the sum of their initial ranks to lower bound the decrease in node ranks; the node masses on the lower part are small enough such that most nodes decreased their rank by at least 1.

For a real subpath $v_k\cdots v_1$ of a right assembly path, we specifically define \emph{small-sized nodes} as nodes $v_i$ with $v_i.s' < v_1.m/2$ on the real subpath, and \emph{large-sized nodes} as all other nodes, i.e., nodes $v_i$ with $v_i.s'\geq v_1.m / 2$.
As the node sizes of the real subpath after the assembly pass, $\{v_i.s'\}_{i = 1}^k$, are increasing, there exists a threshold $\tau$, such that $v_i$ is a small-sized node if and only if $i < \tau$.
Although this threshold differs from the proof of \cref{thm:assembly-node-rank-increase-lemma}, it provides a better insight into small-sized nodes, as we will see in \cref{thm:assembly-potential-small-sized-lemma}.

\begin{lemma}
    \label{thm:assembly-potential-small-sized-lemma}
    For each real subpath, among all small-sized nodes on this subpath with positive rank after the assembly pass, the number of nodes whose rank decreased by at most $1$ during the assembly pass is at most $\lg\lg n + 1$.
\end{lemma}

\begin{proof}
    Denote the real subpath as $v_k\cdots v_1$, and denote $\tau$ as the threshold between small-sized and large-sized nodes,
    i.e., $v_i.s' < v_1.m/2$ if and only if $i < \tau$.
    When $\tau \leq 1$, there are no small-sized nodes; thus, \cref{thm:assembly-potential-small-sized-lemma} trivially holds.
    We now consider the case that $\tau > 1$.


    For $1\leq i < \tau$, because $v_2v_1, \cdots, v_iv_{i-1}$ are right assembly links, $v_1, \cdots, v_i$ must be in right-to-left order before the assembly pass, which makes $v_1.m\leq v_i.m$.
    Furthermore, $v_i.s'\geq v_i.s$, because node sizes are non-decreasing over time.
    Therefore $v_i.r = \lg\lg(v_i.m/v_i.s)\geq \lg\lg (v_1.m/v_i.s')$.

    We now count the number of nodes whose rank decreased by at most 1.
    If $v_i.r' + 1\geq v_i.r$ and $v_i.r' > 0$, then we can replace the ``$\lg$'' function in the definition of $v_i.r'$ by ``$\log_2$''; therefore, $1 + \log_2\log_2(v_i.m'/v_i.s')\geq \log_2\log_2(v_i.m/v_i.s)$.
    Because $v_i.s'\geq v_i.s$ and $v_i.m\geq v_1.m$, this simplifies to \(v_1.m\leq (v_{i + 1}.s')^2/v_i.s'\).
    After the assembly pass, on the real subpath, we have $1\leq v_1.s' < \cdots < v_{\tau - 1}.s'$.
    Through induction, if there are $j$ different nodes with node rank reduced by at most $1$ in $v_1\cdots v_{\tau-2}$ in the assembly pass, then $(v_1.m)^{2^j-1}\leq (v_{\tau-1}.s')^{2^j}$.
    Combining this with the fact that $v_{\tau-1}.s'\leq v_1.m/2$ yields $2^{2^j}\leq v_1.m\leq n$; hence,  $j\leq \lg\lg n$.

    Node $v_{\tau-1}$ might also decrease its rank by at most 1, but it is not considered in the above analysis.
    Adding this one potential node to the above $\lg\lg n$ bound yields \cref{thm:assembly-potential-small-sized-lemma}.
\end{proof}

\cref{thm:assembly-potential-small-sized-lemma} bounds the number of small-sized nodes with rank decreased during the assembly pass by at most 1 for the nodes with positive ranks after the assembly pass.
If other temporary nodes on the right assembly path have their rank decreased by at most 1, but they have zero rank after the assembly pass, then they must have rank at most 1 before the assembly pass.
\cref{thm:SmallRankRoot} bounds the number of such nodes.

\begin{lemma}[Lemma 7.6~\cite{SinnamonT25}]
    \label{thm:SmallRankRoot}
    Just before the pairing or assembly pass of a {\sc delete-min} operation, at most $3\lg n + 1$ temporary roots have rank at most $1$.
\end{lemma}

\begin{proof}
    Consider the temporary roots in the heap at some time just before a pairing or assembly pass. Let $v$ be a temporary root with a rank of at most $1$. Then $v.m/v.s \leq 4$. Suppose
$v$ is not the rightmost such root on the root list. Let $w$ be the next such root on the root
list. Then $v.m \geq w.m + v.s$. Together with $v.m/v.s \leq 4$ this implies $v.m \geq (4/3)w.m$. It
follows that if there are $i$ roots $v$ on the root list with $v.m/v.s \leq 4$ then $(4/3)^{i-1} \leq n$. Hence
$i \leq (\lg n)/\lg(4/3) + 1 \leq (5/2) \lg n + 1$.
\end{proof}

\begin{lemma}
    \label{thm:assembly-potential-small-sized}
    The total number of small-sized nodes with rank decreased by at most 1 is at most $\lg\lg n + 1$ per {\sc decrease-key} plus $4\lg n + 5$ per {\sc delete-min}.
\end{lemma}

\begin{proof}
    We count the number of such nodes individually for each right assembly path, then sum them up.

    For each temporary node on a right assembly path, if its rank is decreased by at most 1, but it has zero rank after the assembly pass, then just before the assembly pass, it must be on the root list and its rank must be at most 1.
    By \cref{thm:SmallRankRoot}, before each assembly pass, the number of nodes on the root list with rank at most 1 is bounded by $3\lg n + 1$.

    The remaining quantity to bound is the number of small-sized nodes that have positive rank after the assembly pass and decreased their rank by at most 1.
    For each real subpath $u_i\cdots w_i$, \cref{thm:assembly-potential-small-sized-lemma} bounds the number of such small-sized nodes by $\lg\lg n + 1$, and we charge $\lg\lg n + 1$ credits to $u_i$, the root of this subpath.
    Because $u_i$ is a temporary node and the top node of a maximal real subpath, $u_i$ is either the root or the child of a right assembly k-link of the current {\sc delete-min} just after the assembly pass.
    Therefore, the sum of charges of all real subpaths across all {\sc delete-min} operations is at most $\lg\lg n + 1$ per {\sc delete-min} plus $\lg\lg n + 1$ per right assembly k-link.

    Combining the above bounds with \cref{thm:k-link-to-decrease-key-lemma-original} gives \cref{thm:assembly-potential-small-sized}.
\end{proof}

Next, we upper bound the sum of node ranks of large-sized nodes in \cref{thm:assembly-node-rank-increase-large}.
The proof is almost identical to that of Lemmas~\ref{thm:assembly-node-rank-increase-lemma} and~\ref{thm:assembly-node-rank-increase}, and we defer the proof to the Appendices (\cref{thm:fn-assembly-node-rank-increase-large} with $f(r) = r$ and $M = 2$).

\begin{lemma}
    \label{thm:assembly-node-rank-increase-large}
    Just after an assembly pass, the sum of ranks of all large-sized nodes is at most $2$ per assembly k-link in this {\sc delete-min} plus $2\lg n$.
\end{lemma}

Combining \cref{thm:assembly-potential-small-sized} with \ref{thm:assembly-node-rank-increase-large} gives a lower bound on the total decreases in node ranks in assembly passes, as shown in \cref{thm:assembly-potential}.

\begin{lemma}
    \label{thm:assembly-potential}
    The total decrease in node ranks caused by assembly passes is at least the total number of temporary nodes on all right assembly paths minus $\lg\lg n + 3$ per {\sc decrease-key} minus $9\lg n + 6$ per {\sc delete-min}.
\end{lemma}

\begin{proof}
    This property of the small-sized nodes is proven in \cref{thm:assembly-potential-small-sized}.
    For large-sized nodes, before the assembly pass, they are all on the root list, so all but at most $3\lg n + 1$ of them have rank at least 1 by \cref{thm:SmallRankRoot},
    which means that the sum of their ranks is at least their number minus $3\lg n + 1$ per {\sc delete-min};
    after the assembly pass, their sum is at most $2$ per k-link plus $2\lg n$ per {\sc delete-min} by \cref{thm:assembly-node-rank-increase-large}.
    Therefore, the total decrease in large-sized node ranks must be at least their number minus $2$ per {\sc decrease-key} minus $5\lg n + 1$ per {\sc delete-min}.

    As each temporary node on the right assembly path must either be a large-sized node or a small-sized node, combining these two bounds gives \cref{thm:assembly-potential}.
\end{proof}

As we have lower bounded the decreases in node ranks in terms of the number of temporary nodes on the right assembly paths in \cref{thm:assembly-potential}, and upper bounded the changes in node ranks in \cref{thm:node-rank-increase-decrease}, we are finally ready to bound the number of temporary nodes on right assembly paths.

\begin{theorem}
    \label{thm:temporary-right-assembly-chain}
    The total number of temporary nodes on all right assembly paths is at most $4\lg\lg n + 3$ per {\sc decrease-key} plus $13\lg n + 12$ per {\sc delete-min}.
\end{theorem}

\begin{proof}
    The total number of temporary nodes on right assembly paths minus $\lg\lg n + 3$ per {\sc decrease-key} minus $9\lg n + 6$ per {\sc delete-min} is at most the total decrease in node ranks during assembly passes by \cref{thm:assembly-potential};
    the total decrease in node ranks is at most $3\lg\lg n$ per {\sc decrease-key} plus $4\lg n + 6$ per {\sc delete-min} by Lemma~\ref{thm:node-rank-increase-decrease}.
    Combining these two facts gives \cref{thm:temporary-right-assembly-chain}.
\end{proof}



Recall that the bound on assembly paths is required to bound the number of groups, which is one of the quantities required in the bound of pairing heaps according to Lemma~\ref{thm:num-outer-lemma}.

\begin{corollary}
    \label{thm:num-groups}
    The total number of groups is at most $12\lg\lg n + 9$ per {\sc decrease-key} plus $39\lg n + 37$ per {\sc delete-min}.
\end{corollary}

\begin{proof}
    Combine \cref{thm:temporary-right-assembly-chain} with \cref{thm:num-groups-lemma}.
\end{proof}
\section{Inner Links.}

\label{sec:pairing}

\cref{thm:num-outer-lemma} bounds the number of pairing links in terms of the number of inner links and the number of groups.
As the number of groups is bounded by \cref{thm:num-groups}, in this section, our goal is to bound the number of inner links.

We now adapt the terms from multipass pairing links to inner links.
We say that a pairing pass is the pass-$i$ of a group if it is the $i$-th pairing pass in which at least one node of this group loses a link.
A pairing link is a pass-$i$ link if the current pairing pass is pass-$i$ of the group of the loser.

We first prove a basic property that demonstrates the connection between the inner links and the multipass pairing links as a warm-up.

\begin{lemma}[Analogue of Lemma 7.1~\cite{SinnamonT25}]
    \label{thm:exponential-decay-new}
    Let $G$ be a group.
    At any time between operations, if $k$ inner links of $G$ remain to be done, then the number of undone inner links of $G$ after the next $i$ passes of $G$ is at most $k/2^i$.
\end{lemma}

\begin{proof}
    Relabel the pairing passes such that pass-$1$ is the first pairing pass of $G$ after the given time in \cref{thm:exponential-decay-new}.
    For each $i$, denote $k_i$ as the number of inner links of pass-$i$.
    Hence, $\sum_{i\geq 1}k_i = k$.
    
    For any pass-$i$ of $G$, after pass-$i$, if node $v$ of $G$ is unpaired or wins an outer link, then $v$ must remain as the leftmost or rightmost node of $G$, making it ineligible for an inner link in pass-$(i+1)$.
    Therefore, if $v$ does a pass-$(i+1)$ inner link of $G$, it must win a pass-$i$ inner link of $G$, if $i\geq 1$.
    Thus, both nodes of each pass-$(i+1)$ inner link of $G$ win inner links in pass-$i$, making $k_{i+1}\leq k_i/2$.

    Through induction, $k_{i+j}\leq k_i/2^j$; thus, $\sum_{j\geq 1} k_{i+j}\leq k_i$.
    Note that $\sum_{j \geq 1}k_{i+j}$ is the number of undone inner links after pass-$i$.
    If this is greater than $k/2^i$, then through induction $k_j > k/2^j$ for $j\leq i$; thus, $\sum_{i\geq 1}k_i > \sum_{j = 1}^i k/2^j + \sum_{j \geq 1} k_{i+j} > k$, which forms a contradiction.
    Hence, \cref{thm:exponential-decay-new} holds.
\end{proof}

We then show that bounding the number of real inner pass-2 links is sufficient to bound the total number of inner links.
It plays the same role as the corresponding lemma in the multipass pairing heap analysis, but the proof in this paper requires observing additional properties for standard pairing heaps.

\begin{lemma}[Analogue of Lemma 7.2~\cite{SinnamonT25}]
    \label{thm:inner-to-real-inner}
    The number of inner links is at most 4 per real inner pass-2 link, plus 4 per group, plus 5 per {\sc insert}, plus 8 per {\sc decrease-key}.
\end{lemma}

\begin{proof}
    Let $uv$ be an inner link. We charge the existence of $uv$ to other quantities of the heap:
    If $uv$ is a k-link or f-link: the total number of k-links and f-links is bounded by 1 per {\sc insert} plus 1 per {\sc decrease-key}.
    Otherwise, $uv$ is a d-link, and thus $u$ is temporary. We proceed to charge the one credit required for link $uv$ to other events and quantities of the heap by cases:
    \begin{enumerate}
    \item If $uv$ is of pass-2 or higher:
    \begin{enumerate}
    \item \label{item:real-inner-pass-2+-d-permanent-loser} If $v$ is a permanent node, then we charge it to the pass-1 link won by $v$.
    Note that $v$ must have won a pairing link in its pass-1, because otherwise it is the rightmost node on the root list and remains as the rightmost node of its group during the pairing process, making it ineligible for any inner link of this group.
    Since each k-link or f-link is charged at most once (by the only inner link that the winner loses in its group), the number of inner d-links with permanent losers in pass-2 or higher is at most 1 per {\sc insert} plus 1 per {\sc decrease-key}.
    \item Else, $v$ is a temporary node, and thus $uv$ is a real inner link:
    \begin{enumerate}
    \item \label{item:real-inner-pass-2-d-temporary-loser} If $uv$ is a real inner pass-2 link, then we charge $uv$ to itself.
    \item \label{item:real-inner-pass-3+-d-temporary-loser} If $uv$ is of pass-3 or higher, then $v$ has won a pass-2 inner link, say $vw$. We charge $uv$ to $vw$. Note that $vw$ must either be a k-link (at most 1 per {\sc decrease-key}), or an inner pass-2 d-link (bounded in cases~\ref{item:real-inner-pass-2+-d-permanent-loser} and \ref{item:real-inner-pass-2-d-temporary-loser})
    \end{enumerate}
    \end{enumerate}
    \item Else, $uv$ is of pass-1. We focus on pass-2 of the group:
    \begin{enumerate}
    \item Assume that $u$ is not a member of the group just before pass-2 of the group.
    We charge $uv$ to the event that removes $u$ from the group.
    \begin{enumerate}
    \item The number of charges to removal rule~\ref{item:removal-rule-root} is at most 1 per {\sc delete-min}, bounded by 1 per {\sc insert}.
    \item $u$ cannot be removed by removal rule~\ref{item:removal-rule-pairing}, because the definition of group passes does not allow its nodes to lose pairing links between adjacent passes.
    \item The number of charges to removal rule~\ref{item:removal-rule-decrease-key} is bounded by 1 per k-link, which is 1 per {\sc decrease-key}.
    \item $u$ is a temporary node, thus cannot be removed by rule~\ref{item:removal-rule-win-assembly}.
    \end{enumerate}
    \item On the other hand, assume $u$ is on the root list just before pass-2 of the group.
    We proceed by case analysis on the link with node $u$ during this pass.
    \begin{enumerate}
        \item If $u$ loses an inner link, denoted by $xu$, then we charge $uv$ to $xu$.
        Because $xu$ is an inner link lost by a temporary node, it must either be a k-link (at most 1 per {\sc decrease-key}) or a real inner pass-2 link.
        \item If $u$ wins an inner link, denoted by $uw$, then we charge $uv$ to $uw$.
        Note that $uw$ is a pass-2 inner link; thus, the total charges share the same analysis as the latter part of case~\ref{item:real-inner-pass-3+-d-temporary-loser}.
        \item If $u$ does not win or lose an inner pass-2 link, then $u$ is one of the two leftmost nodes or two rightmost nodes of the group just before pass-2.
        We charge $uv$ to the group of $u$.
        Every group is charged by at most 4 nodes (2 leftmost and 2 rightmost nodes in its pass-2 only).
    \end{enumerate}
    \end{enumerate}
    \end{enumerate}
    Combining all the bounds above gives Lemma~\ref{thm:inner-to-real-inner}.
\end{proof}

With Lemma~\ref{thm:inner-to-real-inner}, we only need to focus on bounding the number of real inner links.
The only remaining piece of our analysis is \cref{thm:num-real-inner}, which is the focus of the remainder of this section.
Indeed, the bound on real inner pass-2 links in \cref{thm:num-real-inner} has terms related to inner links, which appear circular when substituting it into \cref{thm:inner-to-real-inner}.
However, after elementary algebraic manipulations, $1/2$ times the number of inner links is at most $\OO(1)$ per {\sc insert} plus $\OO((\lg\lg n)^2\lg\lg\lg n)$ per {\sc decrease-key} plus $\OO(\lg n)$ per {\sc delete-min}, leading to the final bound on the number of inner links.

\begin{lemma}
    \label{thm:num-real-inner}
    The number of real inner pass-2 links is at most $1/8$ per inner link, plus $\OO((\lg\lg n)^2\lg\lg\lg n)$ per {\sc decrease-key}, plus $\OO(\lg n)$ per {\sc delete-min}.
\end{lemma}

\subsection{Shifted Link Ranks.}

Our bound on the number of real inner pass-2 links is based on further potentials in amortized analysis, namely shifted link ranks, following the framework of Sinnamon and Tarjan~\cite{SinnamonT25}.
We define the shifted link ranks as follows.

For any node $v$, we refer to the winner of the last non-assembly d-link lost by $v$ as the \emph{initial parent} of $v$, if it exists\footnote{When $v$ is a temporary node, this last non-assembly d-link must also be the last real non-assembly link by the definition of real links. We frequently invoke this equivalent definition throughout our proof.}.
For any group $G$ with group member $v$, let $u$ denote the initial parent of $v$.
Then, by assignment rule~\ref{item:rule-create}, $u$ is the node deleted when $G$ is created.
Therefore, nodes from the same group share the same initial parent; thus, both nodes of an inner link share the same initial parent.
Furthermore, $uv$ must be the last non-assembly link lost by node $v$, as otherwise losing a k-link or an f-link causes $v$ to be removed from group $G$ by removal rule~\ref{item:removal-rule-decrease-key}.
These are two of the most important properties that we will implicitly invoke in the discussion of link ranks and shifted link ranks.

We use the following notations to represent node ranks at different time points.
For link $vw$, we use $v.r_{vw}'$ and $w.r_{vw}'$ to denote the rank of $v$ and $w$ just after the link $vw$, respectively,
and we use $v.r_{vw}$ and $w.r_{vw}$ to denote the rank of $v$ and $w$ just before the link $vw$, but after the step-up of the linking if any.

Given a real pairing link $vw$, we use $u$ to denote the initial parent of $w$.
If real pairing link $vw$ is an inner link, then $u$ is also the initial parent of $v$, which implies the existence of link $uv$, and we define the shifted link rank of link $vw$ as $v.r_{uv} - u.r_{uv}'$.
We further denote link $uv$ as the \emph{winner link} of link $vw$.
Note that $uv$, $vw$, and $uw$ are linked at different times, resulting in potential shifts in $n$.
For clarity, we explicitly write $n_{vw}$ as the number of temporary nodes in the heap just after the linkage of $vw$.

The goal of this section is to study the sum of the shifted link ranks of real inner links.
\Cref{sec:final} will provide a bound on the number of inner links in terms of the sum of the shifted link ranks.

To analyze the shifted link rank $v.r_{uv} - u.r_{uv}'$ of real inner links, we split it into three parts: $v$-shift rank $v.r_{uv} - v.r_{vw}'$, $w$-shift rank $v.r_{vw}' - u.r_{uw}'$, and $u$-shift rank $u.r_{uw}' - u.r_{uv}'$.
The sum of the $v$-shift, $w$-shift, and $u$-shift of a link is equal to its shifted link rank.
We analyze each shift individually.

For the $u$-shift and $v$-shift bounds, we follow the proof strategy of \cite{SinnamonT25}. The adaptation to standard pairing heaps is not verbatim, as several steps require local modifications that use properties specific to this setting. At the same time, these modifications occur within a lengthy rank-based argument. For instance, Sinnamon and Tarjan~\cite{SinnamonT25} work with $b$-reduced ranks, which include the usual node ranks as a special case; carrying out the adaptation in full would require restating the corresponding $b$-reduced-rank analogue of \cref{thm:node-rank-increase-decrease} together with its prerequisite lemmas. Since these changes are technical and interleaved with material parallel to the original proof, we defer the full proof of \cref{thm:inner-u-v-shift} to Appendix~\ref{sec:u-v-shift}.

\begin{lemma}
    \label{thm:inner-u-v-shift}
    The sum of the positive terms in $v$-shifts and $u$-shifts of all real inner links is at most $3/32$ per inner link, plus $\OO(\lg\lg n\lg\lg\lg n)$ per {\sc decrease-key}, plus $\OO(\lg n)$ per {\sc delete-min}.
\end{lemma}

We then analyze the $w$-shifts.
We extend the definition of $w$-shift, $v.r_{vw}' - u.r_{uw}'$, to each real non-assembly link $vw$ except for the first real non-assembly link lost by each node, where $uw$ is the last real non-assembly link won over $w$, which is equivalent to $u$ being the initial parent of $w$ just before the linkage of $vw$.
Note that for a general real non-assembly link $vw$, $w$ and $v$ do not necessarily share the same initial parent.
For all other links, we do not define their $w$-shifts, and implicitly exclude them from the discussion on the sum of $w$-shifts.
Our first step is to bound the sum of $w$-shifts of all real non-assembly links, as \cref{thm:w-shift-all} demonstrates.

\begin{lemma}
    \label{thm:w-shift-all}
    The sum of $w$-shifts of all real non-assembly links is at most $\lg\lg n + 3$ per {\sc delete-min}.
\end{lemma}

\begin{proof}
    We sum the $w$-shift for each temporary node individually.
    Let $w$ be a temporary node, and let $v_1w, v_2w, \cdots, v_kw$ be the non-assembly d-links lost by node $w$ throughout the sequence of heap operations in chronological order.
    Note that $v_1w, \cdots, v_kw$ must be real non-assembly links, and the $w$-shift for $v_1w$ is not defined.
    The $w$-shift for $v_{i+1}w$ for each $1\leq i < k$ is defined as $v_{i+1}.r_{v_{i+1}w}' - v_i.r_{v_iw}'$.
    Therefore, the sum of $w$-shifts of $v_2w, \cdots, v_kw$ telescopes to at most $v_k.r_{v_kw}' - v_1.r_{v_1w}'\leq v_k.r_{v_kw}'$.

    We bound the sum of $v_k.r_{v_kw}'$ for each temporary node $w$ with a similar argument to that of \cref{thm:k-link-to-decrease-key-lemma-original}.
    As $v_k.r_{v_kw}'\leq \lg\lg n_{v_kw}$, where $n_{v_kw}$ denotes the number of temporary nodes in the heap just after the linkage of $v_kw$, we only need to bound the sum of $\lg\lg n_{v_kw}$ for all temporary nodes $w$.
    We charge a direct credit of $\lg\lg n_w$ to the deletion of node $w$, where $n_w$ is the number of temporary nodes in the heap just after that deletion.
    Each {\sc delete-min} operation is charged at most once, only by the node deleted; thus, the total amount of charges is bounded by $\lg\lg n$ per {\sc delete-min}.
    Note that the $\lg\lg n_w$ direct credits charged are not sufficient to cover the demanded quantity $\lg\lg n_{v_kw}$, if $n_{v_kw}\geq n_w$.
    We additionally charge $3$ time-shifting credits to each {\sc delete-min}, evenly distributed among the temporary nodes in the heap, such that each node receives $3/(n_w+1)$ time-shifting credits just before the deletion of node $w$.
    Between the linking of $v_kw$ and the deletion of $w$, because each {\sc delete-min} removes one node at a time, there exists a {\sc delete-min} with heap size after the operation equal to every value from $n_w$ to $n_{v_kw} - 1$ in the case $n_w < n_{v_kw}$.
    Therefore, the sum of time-shifting credits $w$ receives between the linking of $v_kw$ and the deletion of $w$ is at least $\sum_{n = n_w}^{n_{v_kw}-1} 3/(n+1)\geq \lg\lg n_{v_kw} - \lg\lg n_w$, which covers the remaining credits required.

    Combining all the bounds above gives \cref{thm:w-shift-all}.
\end{proof}

With \cref{thm:w-shift-all}, to obtain an upper bound on the sum of $w$-shifts of real inner links, we only need to exclude the $w$-shifts from real decrease-key links, real meld links, and real outer links.
As $w$-shifts can be negative, we upper bound the total negated $w$-shift for each type of link to exclude.
For each non-assembly link $vw$ with $u$ as the initial parent of $w$, because the negated $w$-shift is $u.r'_{uw} - v.r'_{vw} \leq u.r'_{uw}$, which is a quantity at the time when $uw$ is linked rather than when $vw$ is linked, we first use a time-shifting lemma to shift the quantity.
Recall that in Section~\ref{sec:preliminaries}, we let $n$ in ``$f(n)$ per entity'' take its value upon the creation of this quantity.
In Lemma~\ref{thm:w-shift-to-link}, this definition means that ``$\lg\lg n$ per such link'' is ``the sum of $\lg\lg n_{vw}$ over each such link $vw$''.

\begin{lemma}
    \label{thm:w-shift-to-link}
    The sum of negated $w$-shifts of real decrease-key links and real meld links is at most $\lg\lg n$ per such link, plus $3$ per {\sc delete-min}.
\end{lemma}

The proof of \cref{thm:w-shift-to-link} is identical to the second half of \cref{thm:w-shift-all}: for link $vw$, we charge $\lg\lg n_{vw}$ direct credits to link $vw$ to (partially) cover the negated $w$-shift $u.r_{uw}' - v.r_{vw}'\leq \lg\lg n_{uw}$, and $3$ time-shifting credits are distributed among all remaining temporary nodes in each {\sc delete-min} to fully cover the remaining part.
We omit the formal proof.

    

$\lg\lg n$ per real decrease-key link is at most $\lg\lg n$ per {\sc decrease-key}, and $\lg\lg n$ per real meld link is bounded in \cref{thm:fn-insert-to-delete-min-lemma} as a preliminary tool towards \cref{thm:insert-to-delete-min}.
Hence, this finishes the analysis on decrease-key and meld links, and we move on to the $w$-shifts of outer links.



Let \(N\) be the maximum number of nodes in any heap at any time during the operation sequence. Before giving the full technical argument, we first indicate where the additional logarithmic factor in the {\sc decrease-key} bound enters. For each real outer link \(vw\), the negated \(w\)-shift is at most \(u.r_{uw}' \leq \lg\lg N\). Thus, a first approximation would bound the total negated \(w\)-shift of all outer links by multiplying \(\lg\lg N\) by an upper bound on the number of outer links.

This approximation captures the right source of the extra factor, but it cannot be used directly. The bound on outer links in \cref{thm:num-outer-lemma} itself contains a term depending on the number of inner links. Substituting that bound immediately would therefore charge an additional \(\lg\lg N\) factor to inner links, causing the quantity we are trying to control to reappear on the right-hand side. This creates a circular dependence rather than a usable estimate. Moreover, the resulting bound would still be expressed in terms of \(N\), whereas the final amortized bounds must be stated in terms of the heap-size parameter \(n\).

The useful heuristic is nevertheless as follows. When the bound on outer links from \cref{thm:num-outer-lemma} is combined with the group bound from \cref{thm:num-groups}, the contribution associated with each {\sc decrease-key} operation is \(\OO(\lg\lg n)\) at the level of link counts. Multiplying this by the worst-case shift scale \(\lg\lg N\) explains the appearance of a squared logarithmic term, up to the additional refinements needed in the final bound. The purpose of the following argument is to make this heuristic rigorous: we prove sharper estimates for the \(w\)-shifts of outer links, use the prerequisites of \cref{thm:num-outer-lemma} to break the circular dependence on inner links, and convert the intermediate bounds from \(N\) to \(n\), avoiding the extraneous \(\lg\lg N\) factors that would otherwise appear for {\sc insert} and {\sc delete-min}.

We focus on a group $G$, and bound the sum of negated $w$-shifts of outer links of this group.
For a real outer link $vw$ with $u$ as the initial parent of $w$, recall that $vw$ belongs to group $G$ if $w$ belongs to group $G$.
Furthermore, all nodes of group $G$ share the same initial parent; thus, $u$ is the initial parent of all nodes of group $G$.
We define the rank of group $G$ as the maximum of $u.r_{uw}'$ among all real links $uw$ with $u$ as the initial parent of $G$, and $w$ as a member of $G$.
If no such link $uw$ exists, then $G$ does not contain temporary nodes and thus has no real outer links, in which case we do not define the rank of $G$ and implicitly exclude it in group rank calculation.
Therefore, the negated $w$-shift of any outer link of $G$ is bounded by $G.r$.
We proceed to bound the sum of negated $w$-shifts in terms of group ranks, as demonstrated in \cref{thm:w-shift-outer-lemma}.

\begin{lemma}[Analogue of \cref{thm:num-outer-lemma}]
    \label{thm:w-shift-outer-lemma}
    The total negated $w$-shift of real outer links of $G$ is at most $1/32$ per inner link of $G$, plus $2G.r(\lg G.r+9)$.
\end{lemma}

\begin{proof}    
    As each negated $w$-shift of real outer links of $G$ is at most $G.r$, the sum of $G.r$ over all outer links of $G$ suffices to cover the sum of negated $w$-shifts of real outer links of $G$.
    
    For any group $G$, it participates in at most 2 outer links per pass: one for its leftmost node, and one for its rightmost node.
    If any pairing pass performs at least $64G.r$ inner links of group $G$, we charge each inner link by $1/32$ to cover the negated $w$-shifts of the at most two outer links of $G$ in this pass.
    The total charge is at most $1/32$ per inner link of $G$.
    We now consider the outer links completed when $G$ contains fewer than $64G.r$ inner links of this pass, and we assume that such a pass exists in $G$.

    We relabel the first pass such that $G$ contains at most $\lceil 64G.r\rceil - 1$ inner links as pass-1.
    The leftmost node and the rightmost node after pass-1 cannot lose further inner links, and all other nodes of $G$ after pass-1 win inner pass-1 links; therefore, the number of inner links of $G$ after pass-1 is at most $\lceil 64G.r\rceil - 1$.

    By \cref{thm:exponential-decay-new}, when $i\geq \lg G.r + 7$, there are at most $(\lceil 64G.r\rceil -1)/2^{\lg G.r + 7-1} < 1$ inner links on or after pass-$i$.
    Therefore, pass-$(\lfloor \lg G.r\rfloor + 8)$ only does outer links; thus, there are at most 4 temporary nodes of $G$ just before pass-$(\lfloor \lg G.r\rfloor + 8)$ (otherwise, the node in the middle is not adjacent to the leftmost or rightmost node, thus always does an inner link), which lose at most 4 other outer links.
    As at most two outer links are performed in each pass, there are at most $2(\lfloor \lg G.r\rfloor + 7)+4\leq 2\lg G.r + 18$ outer links of $G$ starting from pass-1; thus, the charged quantity is at most $2G.r(\lg G.r+9)$.
    
    Summing the quantities above finishes the proof of \cref{thm:w-shift-outer-lemma}.
\end{proof}

As all temporary nodes on the root list are in groups, and real links must have temporary losers, all real outer links belong to a group.
Therefore, summing the bound in \cref{thm:w-shift-outer-lemma} over all groups gives a bound on the sum of negated $w$-shifts of all real outer links.
To bound the sum of $2G.r(\lg G.r + 9)$ over each group $G$, we modify the existing bound on the number of groups from \cref{thm:num-groups-lemma}.
For ease of notation, define $f(G.r) = 2G.r(\lg G.r + 9)$.
Note that $f$ is a non-negative increasing function with $f(0) = 0$.
In the proof below, we also upper bound $f(G.r)$ in terms of $f(\lg\lg n)$ using the charging arguments, which might introduce time-shifting changes if the number of temporary nodes at the charged event differs from that of the charging event.
But, because $f(\lg\lg (n+1))-f(\lg\lg n)\leq 30(\lg(n+1)-\lg n)\leq 30\times 2/(n+1)$, we can use a similar time-shifting argument, with $30\times 2$ time-shifting credits evenly distributed among all remaining temporary nodes after a {\sc delete-min} to cover the insufficiency in direct credits charged at a different time with a potentially different $n$, just like we distribute $1.5\times 2$ time-shifting credits for time-shifting quantities of $\lg\lg n$.

Our proof below requires a generalization of the node rank framework.
We define the $f(r)$-composite rank of a node $v$ as $f(v.r) = f(\lg\lg(v.m/v.s))$.
Similarly, the $f(r)$-composite rank of a group $G$ refers to $f(G.r)$.
The analysis of the changes in $f(r)$-composite ranks is almost identical to that of the node ranks.
We only state the bound on the total changes of $f(r)$-composite ranks, and defer its proof and its prerequisite lemmas to \cref{sec:fn-composite-rank}.

\begin{lemma}[Generalization of \cref{thm:node-rank-increase-decrease}]
    \label{thm:fn-node-rank-increase-decrease}
    Given any function $f$ and value $M$ with $f(0) = 0$ and $0\leq f(\lg x_1) - f(\lg x_2)\leq M(x_1 - x_2)$ for all $0\leq x_2\leq x_1$,
    during any sequence of pairing heap operations:
    \begin{enumerate}
        \item the sum of $f(r)$-composite rank increases is at most $2f(\lg\lg n)$ per {\sc decrease-key} plus $3M\lg n + 4M$ per {\sc delete-min};
    \item this is also an upper bound on the sum of decreases.
    \end{enumerate}
\end{lemma}

\cref{thm:group-to-assembly-chain} and \cref{thm:right-assembly-chain-to-basic} discuss the relationship between groups and assembly passes, where we will revisit the node rank changes on assembly paths.
Recall that for each temporary node $v$ on right assembly paths, we use $v.r$ and $v.r'$ to denote the rank of $v$ before and after the assembly pass, respectively.

\begin{lemma}[Analogue of \cref{thm:num-groups-lemma}]
    \label{thm:group-to-assembly-chain}
    With $f(r) = 2r(\lg r + 9)$ and $M = 30$, the sum of $f(G.r)$ of all groups is at most the sum of $3f(v.r')$ for each temporary node $v$ on all right assembly paths plus $10f(\lg\lg n)$ per {\sc decrease-key} plus $15M\lg n + 20M$ per {\sc delete-min}.
\end{lemma}

\begin{proof}
    For each group $G$, we charge the $f(G.r)$ credits required to different entities according to the assignment rule that creates group $G$.
    As in \cref{thm:num-groups-lemma}, in the context of a given group, we use $v$ to denote the node that the group is created for in rule \ref{item:rule-create}, $\overline v$ to denote the right neighbor of $v$,
    and $u$ to denote the removed node during the {\sc delete-min} operation that formed these groups.
    We also denote $w$ as a node in the group for which $u.r'_{uw}$ is the rank of the group.

    \begin{enumerate}
        \item If a group is created by rule \ref{item:rule-chunk-rightmost}, we do not prepay any credits.
        The total amount of credits required in this case is $f(u.r'_{uw})$.
        By rule \ref{item:rule-chunk-rightmost}, this is the rightmost group; hence, $f(u.r'_{uw})$ is at most the total increases in the $f(r)$-composite rank of $u$ from the beginning of these operations to just after it wins link $uw$.
        Thus, every increase in the $f(r)$-composite rank of a node is charged at most once,
        by the rule \ref{item:rule-chunk-rightmost} group created when deleting this node.
        Therefore, the sum of $f(G.r)$ of all rule \ref{item:rule-chunk-rightmost} groups $G$ is at most $2f(\lg\lg n)$ per {\sc decrease-key} plus $3M\lg n + 4M$ per {\sc delete-min} by \cref{thm:fn-node-rank-increase-decrease}.
        \item If a group is created by rule \ref{item:rule-chunk-assembly},
        then we partially charge the $f(r)$-composite rank of node $u$ on the right assembly path just after the assembly pass that does $u\overline v$.

        Each temporary node on each right assembly path is charged at most once in this case; therefore, the sum of partially charged credits is at most the sum of $f(r)$-composite ranks of all temporary nodes on the right assembly path.

        The amount of partially charged credits is the $f(r)$-composite rank of $u$ just after the assembly pass of $u\overline v$,
        and the required amount of credits is the $f(r)$-composite rank of $u$ after the linkage of $uw$.
        Between the linkage time of $u\overline v$ and $uw$, all real links won by $u$ are lost by a node in the current group; therefore, every increase in the $f(r)$-composite rank of a node is charged at most once,
        by the group of the next real child of node $u$.
        Thus, the sum of extra credits required is at most the sum of increases in $f(r)$-composite rank of all temporary nodes,
        which is at most $2f(\lg\lg n)$ per {\sc decrease-key} plus $3M\lg n + 4M$ per {\sc delete-min} by \cref{thm:fn-node-rank-increase-decrease}.

        \item If a group is created by rule \ref{item:rule-singleton-chain},
        then we partially charge the $f(r)$-composite rank of node $v$ the next time $v$ is on the right assembly path.

        Each temporary node on the right assembly path is charged at most once in this case,
        by the group of the temporary node.
        Therefore, the total amount of prepaid credits is at most the sum of $f(r)$-composite ranks of all temporary nodes on all right assembly paths.

        The required amount of credits is $f(u.r'_{uw})$.
        As the group matches rule \ref{item:rule-singleton-chain},
        $v$ is the only node in the group, so $v$ is the maximizer node attaining the group rank, denoted by $w$.
        Thus, the required amount of credits is $f(u.r'_{uv})$.
        Furthermore, $u.r_{uv}'\leq v.r_{uv}$; thus, the required amount of credits is at most $f(v.r_{uv})$.
        The amount of prepaid credits is the $f(r)$-composite rank of $v$ when $v$ is first on the right assembly path while in the group; thus, the amount of extra credits required is at most the sum of decreases in the $f(r)$-composite rank of $v$ from just before the linkage time of $uv$ to the next time $v$ is on the right assembly path.
        Every decrease in $f(r)$-composite rank of a node can be charged at most once for extra credits of rule \ref{item:rule-singleton-chain} groups, by its group at the next time it is on a right assembly path.
        Thus, the sum of extra credits required is at most the sum of decreases in $f(r)$-composite ranks, which is at most $2f(\lg\lg n)$ per {\sc decrease-key} plus $3M\lg n + 4M$ per {\sc delete-min} by \cref{thm:fn-node-rank-increase-decrease}.

        \item If a group is created by rule \ref{item:rule-chunk-duplicate}, we prepay credits equal to the $f(r)$-composite rank of the group of $\overline v$.

        As the group of $\overline v$ is a rule \ref{item:rule-singleton-chain} group, the amount of prepaid credits is at most the sum of $f(r)$-composite rank of all temporary nodes on right assembly paths plus $2f(\lg\lg n)$ per {\sc decrease-key} plus $3M\lg n + 4M$ per {\sc delete-min}.

        The amount of prepaid credits for a group is the $f(r)$-composite rank of $u$ just after $u\overline v$ is linked,
        and the $f(r)$-composite rank of the group is the $f(r)$-composite rank of $u$ just after $uw$ is linked for some node $w$ in the group of $v$.
        Thus, the amount of extra credits required is at most the sum of increases in the $f(r)$-composite rank of $u$ between the linkage time of $u\overline v$ and $uw$.
        Because all real children of $u$ after the linkage of $u\overline v$ and before the linkage of $uw$ are nodes in the same group as $v$ and $w$, every increase in the $f(r)$-composite rank of a node $u$ is charged at most once,
        by the group of the next real child of $u$.
        Thus, the amount of extra credits is at most the sum of increases in the $f(r)$-composite rank of all temporary nodes,
        which is at most $2f(\lg\lg n)$ per {\sc decrease-key} plus $3M\lg n + 4M$ per {\sc delete-min} by \cref{thm:fn-node-rank-increase-decrease}.
    \end{enumerate}

    Adding everything up gives \cref{thm:group-to-assembly-chain}.
\end{proof}

We proceed to bound the sum of $f(v.r')$ for each temporary node $v$ on right assembly paths.
The proof invokes \cref{thm:fn-k-link-to-decrease-key-lemma} and \cref{thm:fn-assembly-node-rank-increase-large} from the Appendices, which are generalizations for composite ranks of \cref{thm:k-link-to-decrease-key-lemma-original} on time-shifting quantities and \cref{thm:assembly-node-rank-increase-large} on node rank bounds on large-sized nodes, respectively.
Please refer to Appendices~\ref{sec:potential} and \ref{sec:fn-composite-rank} for their formal statements and proofs.

\begin{lemma}
    \label{thm:right-assembly-chain-to-basic}
    For any non-negative function $f$ and numbers $M_1, M_2$ with $f(0) = 0$ and $f(\lg x_1)\lg x_1 - f(\lg x_2)\lg x_2\leq M_1(x_1 - x_2)$ and $0\leq f(\lg x_1) - f(\lg x_2)\leq M_2(x_1 - x_2)$ for $0\leq x_2\leq x_1$, the sum of $f(v.r')$ over each temporary node $v$ on right assembly paths is at most $3f(\lg\lg n)\lg\lg n + f(\lg\lg n) + M_2$ per {\sc decrease-key} plus $(6M_1+2M_2)(\lg n+1)$ per {\sc delete-min}.
\end{lemma}

\begin{proof}
    Suppose $v$ is a temporary node on a right assembly path. We still use $v.r$ and $v.r'$ to denote the rank of $v$ just before and after the assembly pass, respectively.

    If the rank of $v$ is decreased by at least 1,
    i.e., $v.r'\leq v.r - 1$,
    then $v.r\cdot f(v.r) - v.r'\cdot f(v.r') = (v.r - v.r') f(v.r') + v.r(f(v.r) - f(v.r'))\geq f(v.r')$,
    which means that the $rf(r)$-composite rank of $v$ is decreased by at least $f(v.r')$ during this assembly pass.
    The sum of $rf(r)$-composite rank decreases of all temporary nodes is at most $2f(\lg\lg n)\lg\lg n$ per {\sc decrease-key} plus $3M_1\lg n + 4M_1$ per {\sc delete-min}; thus, the sum of $f(r)$-composite rank of all temporary nodes whose rank is decreased by at least 1 is at most $2f(\lg\lg n)\lg\lg n$ per {\sc decrease-key} plus $3M_1\lg n + 4M_1$ per {\sc delete-min}.

    If $v$ is a small-sized node on the right assembly path with a positive rank, but the rank of $v$ is decreased by at most $1$, then we argue as in \cref{thm:assembly-potential-small-sized}. 
    \cref{thm:assembly-potential-small-sized-lemma} indicates that there are at most $1 + \lg\lg n$ such nodes on each subpath.
    Because the $f(r)$-composite rank of every temporary node is bounded by $f(\lg\lg n)$, the sum of $f(r)$-composite rank of all such nodes on each real subpath is at most $f(\lg\lg n)(1 + \lg\lg n)$, and we charge $f(\lg\lg n)(1 + \lg\lg n)$ credits to the root of each real subpath.
    As the root of each real subpath is either a root or a temporary k-link loser, the total charges are at most $f(\lg\lg n)(1 + \lg\lg n)$ per {\sc delete-min} plus $f(\lg\lg n)(1 + \lg\lg n)$ per right assembly k-link.
    The charges to k-links are at most $f(\lg\lg n)(1 + \lg\lg n)$ per {\sc decrease-key} plus $2(M_1+M_2)$ per {\sc delete-min} by \cref{thm:fn-k-link-to-decrease-key-lemma}, and the charges to {\sc delete-min} operations are at most $(M_1 + M_2)\lg n$ by the assumptions on $f, M_1, M_2$ in the lemma statement.

    For large-sized nodes,  \cref{thm:fn-assembly-node-rank-increase-large} implies that the sum of their $f(r)$-composite ranks is at most $M_2$ per {\sc decrease-key} plus $M_2\lg n$ per {\sc delete-min}.

    Adding the bounds above gives \cref{thm:right-assembly-chain-to-basic}.
\end{proof}

\begin{lemma}
    \label{thm:w-shift-outer}
    The sum of negated $w$-shifts of all real outer links is at most $1/32$ per inner link, plus $\OO((\lg\lg n)^2\lg\lg\lg n)$ per {\sc decrease-key}, plus $\OO(\lg n)$ per {\sc delete-min}.
\end{lemma}

\begin{proof}
    Combining \cref{thm:w-shift-outer-lemma} and \cref{thm:group-to-assembly-chain} with \cref{thm:right-assembly-chain-to-basic} on parameters $f(r)=6r(\lg r + 9)$ and $M_1 = 100, M_2 = 80$ gives \cref{thm:w-shift-outer}.
\end{proof}

\begin{lemma}
    \label{thm:w-shift-inner}
    The sum of $w$-shifts of all real inner links is at most $1/32$ per inner link, plus $\OO((\lg\lg n)^2\lg\lg\lg n)$ per {\sc decrease-key}, plus $\OO(\lg n)$ per {\sc delete-min}.
\end{lemma}

\begin{proof}
    The sum of $w$-shifts for all real non-assembly links is bounded in \cref{thm:w-shift-all}.
    Excluding the total $w$-shift of real decrease-key links and  real meld links (bounded in \cref{thm:w-shift-to-link} with \cref{thm:fn-insert-to-delete-min-lemma}), and the total $w$-shift of real outer links (bounded in \cref{thm:w-shift-outer}) gives \cref{thm:w-shift-inner}.
\end{proof}

\begin{theorem}
    \label{thm:limited-shifted}
    The sum of the shifted link ranks of all real inner links is at most $1/8$ per inner link, plus $\OO((\lg\lg n)^2\lg\lg\lg n)$ per {\sc decrease-key}, plus $\OO(\lg n)$ per {\sc delete-min}.
\end{theorem}

\begin{proof}
    Combine \cref{thm:inner-u-v-shift} with \cref{thm:w-shift-inner}.
\end{proof}

\subsection{The Final Bound on Running Time.}

\label{sec:final}

With \cref{thm:limited-shifted}, we only need to close the gap between the total shifted ranks of the real inner pass-2 links and the total number of inner links.
The node and link rank framework of \cite{SinnamonT25} contains such a bridge over this gap, and we adapt its claims to the standard pairing heap.

\begin{lemma}
    \label{thm:num-small-shifted-rank-limited-link}
    The number of real inner pass-2 links with shifted link rank less than 1 is at most $3\lg\lg n + 1$ per {\sc decrease-key} plus $7\lg n + 8$ per {\sc delete-min}.
\end{lemma}

\begin{proof}
    An assembly link or a phantom link can never be the winner link over any other real link.
    Because each node wins at most one inner link per pass, a non-assembly real link can be the winner of at most one pass-$2$ inner link.
    Therefore, to bound the number of real inner pass-2 links with shifted link rank less than 1, it suffices to bound the number of their winner links.

    We bound the number of such winner links that are pairing links.
    For each pairing link $uv$, if both $u$ and $v$ have positive ranks after the linkage of $uv$, then $v.s_{uv}' = v.s_{uv}$, $v.m_{uv} = u.m_{uv}'$ (recall that $v.m_{uv}$ is after step-up if $uv$ is a right link), and $v.m_{uv}'\leq u.s'_{uv}$, which implies the following inequality:
    \[ 2^{v.r_{uv}'} = \log_2\frac{v.m_{uv}'}{v.s_{uv}'} = \log_2\frac{v.m_{uv}}{v.s_{uv}'} - \log_2\frac{v.m_{uv}}{v.m_{uv}'} \leq \log_2\frac{v.m_{uv}}{v.s_{uv}} - \log_2\frac{u.m_{uv}'}{u.s_{uv}'} = 2^{v.r_{uv}} - 2^{u.r_{uv}'}\]
    
    If this pairing link $uv$ is the winner link of a real inner pass-2 link with shifted link rank at most 1, then $v.r_{uv} - u.r_{uv}'\leq 1$. Hence, $2^{v.r'_{uv}}\leq 2^{v.r_{uv}} - 2^{u.r_{uv}'}\leq 2^{v.r_{uv} - 1}$; thus, the rank of $v$ decreases by at least 1 during the linkage of $uv$.
    
    As the above analysis on node rank decrease is dependent on the positivity of the node ranks just after the linkage, we count the number of pairing links with and without this positivity separately:
    \begin{enumerate}
        \item The number of $uv$ satisfying $v.r_{uv}'\leq v.r_{uv} - 1$ is at most the sum of decreases in node ranks.

        The number of links $uv$ that satisfy this condition is at most $3\lg\lg n$ per {\sc decrease-key} plus $4\lg n + 6$ per {\sc delete-min} by \cref{thm:node-rank-increase-decrease}.
    \item If a link satisfies $v.r_{uv} - u.r_{uv}' < 1$ but not $v.r_{uv}'\leq v.r_{uv} - 1$,
    then $u.r_{uv}' = 0$ or $v.r_{uv}' = 0$.
    If $u.r_{uv}' = 0$, then $v.r_{uv} < 1 + u.r_{uv}' = 1$;
    if $v.r_{uv}' = 0$, then $v.r_{uv}' > v.r_{uv} - 1$ implies that $v.r_{uv} < 1$.
    As the pairing pass is from left to right, the pairing link process before the linkage of $uv$ does not change the size, mass, or rank of node $v$.
    Furthermore, because the step-up process of node $v$ does not decrease the rank of $v$, and the rank of $v$ after the step-up is still smaller than 1, the rank of $v$ must be smaller than 1 at the beginning of the pairing pass as well.

    Therefore, the number of links in this case is at most the number of nodes with rank smaller than 1 before the pairing pass on the root list,
    which is at most $3\lg n + 1$ per {\sc delete-min} by \cref{thm:SmallRankRoot}.
    \end{enumerate}
    Combining the above bounds gives that the total number of pairing links that are winner links of real inner pass-2 links with shifted rank smaller than 1 is at most $3\lg\lg n$ per {\sc decrease-key} plus $7\lg n + 7$ per {\sc delete-min}.

    If a winner link is not a pairing link, then it must either be a decrease-key link or a real meld link.
    The number of decrease-key links is at most 1 per {\sc decrease-key}.
    Each real meld link decreases the number of heaps with temporary nodes by 1, and the number of heaps with temporary nodes is only increased when a new temporary node is created by the {\sc insert} operation, by only 1.
    Therefore, the number of real meld links is at most the number of temporary nodes, which is 1 per {\sc delete-min}.
    Combining this bound with the analysis on winner pairing links gives \cref{thm:num-small-shifted-rank-limited-link}.
\end{proof}

With all the lemmas we have proven, we are finally ready to bound the total number of real inner pass-2 links through \cref{thm:num-real-inner}.

\begin{proof}[Proof of \cref{thm:num-real-inner}]
    For each real inner link $vw$, its shifted rank $v.r_{uv} - u.r_{uv}'$ is non-negative:
    \begin{itemize}
        \item If $uv$ is a real meld or decrease-key link, then $u.r_{uv}' = 0$;
        \item If $uv$ is a real pairing link, then $v.m_{uv} \geq u.m'_{uv}$ (recall that $v.m_{uv}$ is the mass after the step-up if $uv$ is a right link) and $v.s_{uv}\leq u.s'_{uv}$ imply that $v.m_{uv}/v.s_{uv}\geq u.m'_{uv}/u.s'_{uv}$, which implies $v.r_{uv} \geq u.r_{uv}'$.
    \end{itemize}
    Therefore, the total number of real inner links with shifted rank at least 1 is bounded by the sum of the shifted ranks of real inner links, which is bounded by \cref{thm:limited-shifted}.
    \cref{thm:num-small-shifted-rank-limited-link} bounds the number of real inner pass-2 links with shifted rank smaller than 1.
    Combining these two lemmas gives \cref{thm:num-real-inner}.
\end{proof}

\begin{theorem}
    \label{thm:num-inner}
    The number of inner links is at most $\OO(1)$ per {\sc insert} plus\\ $\OO((\lg\lg n)^2\lg\lg\lg n)$ per {\sc decrease-key} plus $\OO(\lg n)$ per {\sc delete-min}.
\end{theorem}

\begin{proof}
    By Lemmas~\ref{thm:inner-to-real-inner}, \ref{thm:num-real-inner}, and \cref{thm:num-groups}, the number of inner links is at most $1/2$ times the number of inner links, plus $\OO(1)$ per {\sc insert}, plus $\OO((\lg\lg n)^2\lg\lg\lg n)$ per {\sc decrease-key}, plus $\OO(\lg n)$ per {\sc delete-min}.
    By moving the term ``$1/2$ per inner link'' from the right to the left, we see that $1/2$ times the number of inner links is bounded by $\OO(1)$ per {\sc insert} plus $\OO((\lg\lg n)^2\lg\lg\lg n)$ per {\sc decrease-key} plus $\OO(\lg n)$ per {\sc delete-min}, which finishes the proof.
\end{proof}

\begin{theorem}
    \label{thm:main}
    A sequence of pairing heap operations starting from an empty collection of heaps takes
    $\OO((\lg\lg n)^2\lg\lg\lg n)$ amortized time per {\sc decrease-key}, $\OO(\lg n)$ amortized time per {\sc delete-min},
    and $\OO(1)$ amortized (and worst-case) time for all other operations.
\end{theorem}

\begin{proof}
    The total numbers of links performed by each operation are listed below:
    \begin{enumerate}
    \item Every {\sc insert} and {\sc meld} performs at most 1 link.
    \item Every {\sc decrease-key} performs at most 1 link.
    \item The number of pairing links in {\sc delete-min} operations is bounded as follows:
    \begin{enumerate}
        \item The number of inner links is bounded by \cref{thm:num-inner}.
        \item The number of outer links is bounded by \cref{thm:num-outer-lemma}, \cref{thm:num-groups}, and \cref{thm:num-inner}.
    \end{enumerate}
    \item Suppose a {\sc delete-min} operation has $k$ roots just before the pairing pass with $k\geq 1$.
    As each link decreases the number of roots by 1, the {\sc delete-min} operation does $k - 1$ links.
    Notice that the pairing pass does $\lfloor k/2\rfloor\geq (k-1)/2$ links, and therefore does at least half of the links.
    \end{enumerate}
    Combining the bounds above gives \cref{thm:main}.
\end{proof}

\section{Conclusion.}
\label{sec:conclusion}

In this paper, we have proven that standard pairing heaps support {\sc decrease-key} in amortized \(\OO((\log\log n)^2\log\log\log n)\) time, {\sc delete-min} in amortized \(\OO(\log n)\) time, and all other heap operations in amortized \(\OO(1)\) time. The known lower bound for {\sc decrease-key} is amortized \(\Omega(\log\log n)\), if the other operations have the stated time bounds.  Thus, the current proof leaves a factor of $\log\log n \log\log\log n$ gap in the amortized time bound of {\sc decrease-key}, which we will complete in the full version of this paper.

In our companion paper we obtained a better bound of $\OO(\log\log n\log\log\log n)$ time for {\sc decrease-key} in lazy pairing heaps and pure pairing heaps, off by a factor of $\log\log\log n$ from the lower bound and matching Sinnamon and Tarjan's result~\cite{sinnamon2023MultipassConference, SinnamonT25} for multipass pairing heaps. The additional techniques that we show in the full version of our paper is sufficient to prune another $\log\log\log n$ factor from the upper bound, which completely matches the lower bound. 

\paragraph{Declaration on AI Tool Use.}
In the presented version, the authors used ChatGPT 5.6 and 6-Astra as a post-drafting review aid to flag possible calculation errors, notation inconsistencies, and gaps in reasoning. 
In the full version, GPT 6.3-Astra was used to tighten the bounds.
Any resulting revisions were written by the authors. The authors assume responsibility for all content.
\newpage
\printbibliography

@article{SinnamonT25,
author = {Sinnamon, Corwin and Tarjan, Robert E.},
title = {Efficiency of Self-Adjusting Heaps},
year = {2025},
issue_date = {October 2025},
publisher = {Association for Computing Machinery},
address = {New York, NY, USA},
volume = {21},
number = {4},
issn = {1549-6325},
doi = {10.1145/3708989},
journal = {ACM Trans. Algorithms},
month = sep,
eid = {37},
pagetotal = {39}
}

@misc{sinnamon2022simpler,
      title={A Simpler Proof that Pairing Heaps Take $\mathrm{O}(1)$ Amortized Time per Insertion}, 
      author={Corwin Sinnamon and Robert Tarjan},
      year={2022},
      eprint={2208.11791},
      archivePrefix={arXiv},
      primaryClass={cs.DS}
}

@article{Fib1987,
author = {Fredman, Michael L. and Tarjan, Robert Endre},
title = {Fibonacci heaps and their uses in improved network optimization algorithms},
year = {1987},
issue_date = {July 1987},
publisher = {Association for Computing Machinery},
address = {New York, NY, USA},
volume = {34},
number = {3},
issn = {0004-5411},
doi = {10.1145/28869.28874},
journal = {J. ACM},
month = jul,
pages = {596--615},
numpages = {20}
}

@INPROCEEDINGS{Dijkstra2024,
  author={Haeupler, Bernhard and Hladík, Richard and Rozhoň, Václav and Tarjan, Robert E. and T\v{e}tek, Jakub},
  booktitle={IEEE 65th Annual Symposium on Foundations of Computer Science ({FOCS} 2024)}, 
  title={Universal Optimality of {Dijkstra} Via Beyond-Worst-Case Heaps}, 
  year={2024},
  pages={2099--2130},
  doi={10.1109/FOCS61266.2024.00125}
  }

@inproceedings{sort2025,
author = {Bernhard Haeupler and Richard Hladík and John Iacono and Václav Rozhoň and Robert E. Tarjan and Jakub T\v{e}tek},
title = {Fast and Simple Sorting Using Partial Information},
booktitle = {Proceedings of the 2025 Annual ACM-SIAM Symposium on Discrete Algorithms (SODA)},
publisher = {Society for Industrial and Applied Mathematics},
year = {2025},
chapter = {},
pages = {3953--3973},
doi = {10.1137/1.9781611978322.134}
}

@Article{pairing1986,
author={Fredman, Michael L.
and Sedgewick, Robert
and Sleator, Daniel D.
and Tarjan, Robert E.},
title={The pairing heap: A new form of self-adjusting heap},
journal={Algorithmica},
year={1986},
month=nov,
day={01},
volume={1},
number={1--4},
pages={111--129},
issn={1432-0541},
doi={10.1007/BF01840439}
}

@misc{libstdc++,
author = {Tavory, Ami and Dreizin, Vladimir and Kosnik, Benjamin},
title={Policy-Based Data Structures},
howpublished={in The GNU C++ Library Manual},
url={https://gcc.gnu.org/onlinedocs/libstdc++/manual/policy_data_structures.html},
urldate={2026-09-29}
}

@article{LibJheap,
title = {{JHeaps}: An open-source library of priority queues},
journal = {SoftwareX},
volume = {16},
eid = {100869},
year = {2021},
issn = {2352-7110},
doi = {10.1016/j.softx.2021.100869},
author = {Dimitrios Michail}
}

@article{lowerbound1999,
author = {Fredman, Michael L.},
title = {On the efficiency of pairing heaps and related data structures},
year = {1999},
issue_date = {July 1999},
publisher = {Association for Computing Machinery},
address = {New York, NY, USA},
volume = {46},
number = {4},
issn = {0004-5411},
doi = {10.1145/320211.320214},
journal = {J. ACM},
month = jul,
pages = {473--501},
numpages = {29}
}

@InProceedings{iacono2000constantinsertion,
author="Iacono, John",
title="Improved Upper Bounds for Pairing Heaps",
booktitle="Algorithm Theory -- {SWAT} 2000",
year="2000",
publisher="Springer Berlin Heidelberg",
address="Berlin, Heidelberg",
doi="10.1007/3-540-44985-X_5",
pages="32--45",
isbn="978-3-540-44985-0"
}

@misc{iacono2014tightlowerbounddecreasekey,
      title={A Tight Lower Bound for Decrease-Key in the Pure Heap Model}, 
      author={Iacono, John and {\"O}zkan, {\"O}zg{\"u}r},
      year={2014},
      eprint={1407.6665},
      archivePrefix={arXiv},
      primaryClass={cs.DS}
}

@article{AmrVariant,
author = {Elmasry, Amr},
title = {Toward Optimal Self-Adjusting Heaps},
year = {2017},
issue_date = {October 2017},
publisher = {Association for Computing Machinery},
address = {New York, NY, USA},
volume = {13},
number = {4},
issn = {1549-6325},
doi = {10.1145/3147138},
journal = {ACM Trans. Algorithms},
month = nov,
eid = {55},
numpages = {14}
}

@inproceedings{SmoothInvention2018,
author = {Kozma, L\'{a}szl\'{o} and Saranurak, Thatchaphol},
title = {Smooth heaps and a dual view of self-adjusting data structures},
year = {2018},
isbn = {9781450355599},
publisher = {Association for Computing Machinery},
address = {New York, NY, USA},
doi = {10.1145/3188745.3188864},
booktitle = {Proceedings of the 50th Annual ACM SIGACT Symposium on Theory of Computing},
pages = {801--814},
numpages = {14},
location = {Los Angeles, CA, USA},
series = {STOC 2018}
}

@InProceedings{SlimInvention2021,
  author =	{Hartmann, Maria and Kozma, L\'{a}szl\'{o} and Sinnamon, Corwin and Tarjan, Robert E.},
  title =	{{Analysis of Smooth Heaps and Slim Heaps}},
  booktitle =	{48th International Colloquium on Automata, Languages, and Programming (ICALP 2021)},
  pages =	{79:1--79:20},
  series =	{Leibniz International Proceedings in Informatics (LIPIcs)},
  ISBN =	{978-3-95977-195-5},
  ISSN =	{1868-8969},
  year =	{2021},
  volume =	{198},
  editor =	{Bansal, Nikhil and Merelli, Emanuela and Worrell, James},
  publisher =	{Schloss Dagstuhl -- Leibniz-Zentrum f{\"u}r Informatik},
  address =	{Dagstuhl, Germany},
  URN =		{urn:nbn:de:0030-drops-141482},
  doi =		{10.4230/LIPIcs.ICALP.2021.79}
}

@INPROCEEDINGS{Pettie2005BetterBound,
  author={Pettie, Seth},
  booktitle={46th Annual IEEE Symposium on Foundations of Computer Science (FOCS'05)}, 
  title={Towards a final analysis of pairing heaps}, 
  year={2005},
  pages={174--183},
  doi={10.1109/SFCS.2005.75}}

@phdthesis{phd2022,
author = {Sinnamon, Corwin William},
advisor = {Tarjan, Robert E},
title = {Analysis of Self-Adjusting Heaps},
year = {2022},
isbn = {9798351480961},
publisher = {Princeton University},
school = {Princeton University},
address = {Princeton, NJ},
url = {http://arks.princeton.edu/ark:/88435/dsp019306t252b}
}

@inproceedings{sinnamon2023MultipassConference,
author = {Corwin Sinnamon and Robert E. Tarjan},
title = {A Nearly-Tight Analysis of Multipass Pairing Heaps},
booktitle = {Proceedings of the 2023 Annual ACM-SIAM Symposium on Discrete Algorithms (SODA)},
publisher = {Society for Industrial and Applied Mathematics},
year = {2023},
pages = {535--548},
doi = {10.1137/1.9781611977554.ch23}
}

@inproceedings{sinnamon2023SlimSmoothConference,
author = {Corwin Sinnamon and Robert E. Tarjan},
title = {A Tight Analysis of Slim Heaps and Smooth Heaps},
booktitle = {Proceedings of the 2023 Annual ACM-SIAM Symposium on Discrete Algorithms (SODA)},
pages = {549--567},
publisher = {Society for Industrial and Applied Mathematics},
year = {2023},
doi = {10.1137/1.9781611977554.ch24}
}

@article{elmasry2006workingset,
author = {Elmasry, Amr},
title = {A priority queue with the working-set property},
journal = {International Journal of Foundations of Computer Science},
volume = {17},
number = {06},
pages = {1455--1466},
year = {2006},
doi = {10.1142/S0129054106004510}
}

@article{ELMASRY2012206timefingering,
title = {A priority queue with the time-finger property},
journal = {Journal of Discrete Algorithms},
volume = {16},
pages = {206--212},
year = {2012},
note = {Selected papers from the 22nd International Workshop on Combinatorial Algorithms (IWOCA 2011)},
issn = {1570-8667},
doi = {10.1016/j.jda.2012.04.014},
author = {Amr Elmasry and Arash Farzan and John Iacono}
}

@article{vitterscott1987experiment,
author = {Stasko, John T. and Vitter, Jeffrey Scott},
title = {Pairing heaps: experiments and analysis},
year = {1987},
issue_date = {March 1987},
publisher = {Association for Computing Machinery},
address = {New York, NY, USA},
volume = {30},
number = {3},
issn = {0001-0782},
doi = {10.1145/214748.214759},
journal = {Commun. ACM},
month = mar,
pages = {234--249},
numpages = {16}
}

@inproceedings{alenex2014experiment,
author = {Daniel H. Larkin and Siddhartha Sen and Robert E. Tarjan},
publisher = {Society for Industrial and Applied Mathematics},
title = {A Back-to-Basics Empirical Study of Priority Queues},
booktitle = {2014 Proceedings of the Meeting on Algorithm Engineering and Experiments (ALENEX)},
pages = {61--72},
doi = {10.1137/1.9781611973198.7},
year = 2014
}

@misc{purepairingheaps,
      title={Pure Pairing Heaps}, 
      author={Robert E. Tarjan and Xiaoyang Xu},
      year={2026},
      eprint={2607.23118},
      archivePrefix={arXiv},
      primaryClass={cs.DS}
}

@incollection{Tarjan1983,
  author    = {Tarjan, Robert Endre},
  title     = {Heaps},
  booktitle = {Data Structures and Network Algorithms},
  chapter   = {3},
  pages     = {33--43},
  series    = {CBMS-NSF Regional Conference Series in Applied Mathematics},
  number    = {44},
  publisher = {Society for Industrial and Applied Mathematics},
  address   = {Philadelphia, PA},
  year      = {1983},
  doi       = {10.1137/1.9781611970265.ch3}
}

@article{Tarjan1985Amortized,
author = {Tarjan, Robert Endre},
title = {Amortized Computational Complexity},
journal = {SIAM Journal on Algebraic Discrete Methods},
volume = {6},
number = {2},
pages = {306-318},
year = {1985},
doi = {10.1137/0606031}
}

@article{SmoothHeaps2018,
author = {Kozma, L{\'a}szl{\'o} and Saranurak, Thatchaphol},
title = {Smooth Heaps and a Dual View of Self-Adjusting Data Structures},
journal = {SIAM Journal on Computing},
volume = {49},
number = {5},
pages = {STOC18-45-STOC18-93},
year = {2020},
doi = {10.1137/18M1195188}
}
\newpage
\appendix
\section{Time-Shifting Lemmas.}

\label{sec:potential}

To analyze the time-shifting quantities in pairing heaps, we introduce a new concept, namely the \emph{scores}.
Specifically, given any function $f(n)$, the $f(n)$-score of a temporary node is defined to be $f(n)$, where $n$ is the number of temporary nodes in the heap that contains the node.

A fundamental fact about node scores is \cref{thm:potential-increase-decrease}.

\begin{lemma}
    \label{thm:potential-increase-decrease}
    Given any function $f$ and non-negative value $M$ such that $0\leq f(n+1) - f(n)\leq M/(n+1)$ and $f(n)\geq 0$ for each integer $n\geq 0$,
    in any sequence of heap operations starting from an empty collection of heaps,
    \begin{enumerate}
    \item  \label{item:potential-decrease} the sum of decreases in $f(n)$-scores of all temporary nodes is at most $M$ per {\sc delete-min};
    \item  \label{item:potential-increase} the sum of increases in $f(n)$-scores of all temporary nodes is at most $f(n) + M$ per {\sc delete-min}.
    \end{enumerate}
\end{lemma}

\begin{proof}
    {\sc Insert} and {\sc meld} operations increase the score of all temporary nodes.
    {\sc Decrease-key} operations do not change the score of any temporary node.
    Only {\sc delete-min} operations can decrease the node scores.

    Suppose just before a {\sc delete-min} operation, there are $n+1$ temporary nodes in the heap.
    Before removing the root node, we first decrease the score of all temporary nodes, including an imaginary decrease in the score of the root.
    Their scores were decreased from $f(n+1)$ to $f(n)$.
    Therefore, the sum of decreases in node scores within this {\sc delete-min} is at most $(n+1)(f(n+1) - f(n))\leq M$.
    Thus, the sum of decreases in node scores in all heap operations is at most $M$ per {\sc delete-min},
    which finishes the proof of part \ref{item:potential-decrease}.

    After this sequence of operations, there are no temporary nodes in the heap,
    and the sum of scores of all deleted nodes is $f(n)$ per {\sc delete-min}.
    As the initial node scores are non-negative,
    the sum of increases minus the sum of decreases is at most the final value; thus, the sum of increases is at most the sum of decreases plus the final value.
    Therefore, the sum of increases in nodes' scores is at most $f(n) + M$ per {\sc delete-min}.
\end{proof}

With this framework, we can prove \cref{thm:fn-k-link-to-decrease-key-lemma} and \cref{thm:fn-insert-to-delete-min-lemma},
which shift the quantity on k-links and real meld links to {\sc decrease-key} and {\sc delete-min}.

\begin{lemma}[Generalization of \cref{thm:k-link-to-decrease-key-lemma-original}]
    \label{thm:fn-k-link-to-decrease-key-lemma}
    Given any non-negative function $f$ and non-negative value $M$ with $0\leq f(n + 1) - f(n)\leq M/(n+1)$ for each integer $n\geq 0$, in any sequence of heap operations that starts from an empty collection of heaps, the amount $f(n)$ per k-link lost by temporary nodes is at most $f(n)$ per {\sc decrease-key} plus $M$ per {\sc delete-min}.
\end{lemma}

\begin{proof}
    We use the $f(n)$-score as the score.

    We first pay $f(n)$ credits per {\sc decrease-key}.
    The credit required for each k-link lost by a temporary node is partially paid at the {\sc decrease-key} operation that cuts this link.
    The credit required for a k-link lost by a temporary node is its loser's score when the k-link is created, and the amount of credits prepaid is its loser's score when the {\sc decrease-key} operation occurs.
    As $n$ might change between these 2 time points,
    we might need extra credits to cover the full cost.
    The amount of extra credits required for this k-link is at most the sum of the decrease in the loser's score during this period,
    and we charge every decrease in the loser's score during this period for the extra credits.

    Every decrease in a node's score is charged only when the node is a child of a k-link,
    by the extra credits required for this k-link.
    Therefore, every decrease in a score is charged at most once.
    Thus, the total extra credits required are at most $M$ per {\sc delete-min} according to \cref{thm:potential-increase-decrease}.

    The total required quantity, $f(n)$ per k-link,
    is at most the sum of prepaid credits and extra credits, 
    which is at most $f(n)$ per {\sc decrease-key} plus $M$ per {\sc delete-min}.
    Hence, \cref{thm:fn-k-link-to-decrease-key-lemma} holds.
\end{proof}

\cref{thm:fn-insert-to-delete-min-lemma} implements a new technique to remove the $f(\lg\lg n)$ term in {\sc decrease-key}, and its corollary claim in \cref{thm:fn-insert-to-delete-min} directly improves its corresponding statement in the body (\cref{thm:insert-to-delete-min}) and in the multipass analysis by \cite{SinnamonT25} (Lemma 7.21).
This stronger result does not affect the final asymptotic result, as the $f(\lg\lg n)$ term still exists in node rank increases caused by {\sc decrease-key} operations.
Nevertheless, we present it to help future work identify the main bottleneck.

\begin{lemma}
    \label{thm:fn-insert-to-delete-min-lemma}
    Given any non-negative function $f$ and non-negative value $M$ with $0\leq f(n + 1) - f(n)\leq M / (n+1)$ for each integer $n\geq 0$, in any sequence of heap operations starting from an empty collection of heaps, the amount $f(n)$ per real meld link is at most $f(n) + M$ per {\sc delete-min}.
\end{lemma}

\begin{proof}
    We construct an injection from a real meld link to a unique temporary node in the output heap of the {\sc insert} or {\sc meld} operation.
    If such a map exists, we prepay $f(n)$ credits per {\sc delete-min}. These credits are then used to partially cover the required credits for the real meld link, as they are prepaid for the mapped temporary node.
    We use the $f(n)$-score as the score.
    The prepaid credits of a real meld link are the mapped temporary node's score when the node is removed,
    and the required credits of a real meld link are the mapped temporary node's score when the link is formed,
    which happens before the node is removed.
    Thus, it is sufficient to charge every decrease in the mapped node's score for the extra credits required for this link.
    Every decrease in a node's score is charged only if the injection maps the corresponding real meld link to that node, and the injection maps each node at most once.
    Therefore, the total extra credits required is at most the sum of all decreases in node scores, which is at most $M$ per {\sc delete-min}.
    Thus, the sum of all credits required,
    i.e., $f(n)$ per real meld link,
    is at most $f(n) + M$ per {\sc delete-min}.

    The remainder of the proof focuses on finding such an injection from real meld links to temporary nodes in the output heap.
    Given a real meld link, we take the last deleted node from each of the two input heaps of the {\sc insert/meld} operation that creates this link.
    We then map the real meld link to the earlier deleted node of the latest deleted nodes of the two heaps.
    We now prove that this mapping is an injection,
    i.e., every node is mapped at most once.

    We prove the following claim by induction:
    Just before an operation, if a heap contains temporary nodes,
    then its last removed temporary node is not mapped from any real meld link before the current operation.
    Initially, there are no heaps; thus, the claim is satisfied.
    We make the inductive hypothesis that the claim is satisfied just before an operation.
    We now prove that the claim also holds just after this operation:
    \begin{itemize}
        \item If this operation is {\sc delete-min}, then: 1) either it deletes the only temporary node in the heap, which makes the heap contain no temporary nodes after this operation, and thus satisfies the claim;
        2) or there are still temporary nodes in the heap. Then the last removed temporary node remains in the heap, and is still not mapped by any previous real meld link.
        \item If this operation is {\sc meld}, then the last removed node in the output heap is the last removed node in one of the two input heaps,
        if it exists.
        By the inductive hypothesis, the last removed node in the output heap is not mapped from any previous real meld links.
        \begin{itemize}
            \item If the current {\sc meld} operation does not create any real meld links, then no new nodes are mapped in the current {\sc meld} operation;
            \item If the current {\sc meld} operation creates a real meld link, then both input heaps contain temporary nodes.
            Between the latest removed nodes in the two heaps,
            the earlier removed one is mapped by the current real meld link,
            and the later removed one becomes the latest removed node in the output heap.
            Therefore, the latest removed node in the output heap is still not mapped by the current {\sc meld} operation.
        \end{itemize}
        In either case, the latest removed node in the output heap is not mapped by the current {\sc meld} operation.
        As previous real meld links do not map it,
        it stays unmapped until just before the next operation.
        \item If this operation is {\sc insert}, the pairing heap creates a new heap for the newly inserted key and then does a {\sc meld} operation.
        The newly created heap also satisfies this property because its only node is freshly made; thus, it is either permanent or temporary but never mapped by previous real meld links.
        The remainder of the proof follows that of {\sc meld}.
        \item All other heap operations do not change the set of temporary nodes in the affected heap, and do not map any nodes.
    \end{itemize}
    The above analysis makes the claim hold just before the next operation if the inductive hypothesis is true.
    We can then prove the claim by induction.

    Therefore, just before any real meld link is created, both input heaps of the {\sc insert} or {\sc meld} operation have their last deleted temporary nodes unmapped by previous heap operations.
    Thus, by the mapping rule, no node can be mapped twice, which means that the mapping is an injection.
    This finishes the proof of the initial assumption, and therefore finishes the proof of \cref{thm:fn-insert-to-delete-min-lemma}.
\end{proof}

\section{Generalized Node Ranks.}

\label{sec:fn-composite-rank}

In this section, we replay the analysis of node ranks in \cref{sec:node-rank} and Section 7.4 of \cite{SinnamonT25}.
We directly prove results in the language of $f(r)$-composite ranks, with the ultimate goal of proving \cref{thm:fn-node-rank-increase-decrease}.
Recall that given a function $f$, the $f(r)$-composite rank of node $v$ is defined as $f(v.r)$, where $v.r$ is the rank of $v$.


\begin{lemma}[Generalization of \cref{thm:decrease-key}]
    \label{thm:fn-decrease-key}
    Given any non-negative increasing function $f$,
    a {\sc decrease-key} operation can only increase the $f(r)$-composite rank of the loser node, by at most $f(\lg\lg n)$.
\end{lemma}

\begin{proof}
    When a {\sc decrease-key} operation cuts a link $uv$, no node has its mass or size changed, because $uv$ is a phantom link.

    When a {\sc decrease-key} operation creates a link $wx$:
    \begin{itemize}
        \item If the winner node $w$ is temporary, both $w.s$ and $w.m$ are increased by the same amount ($x.s$ if $wx$ is real, 0 otherwise); thus, $w.r = \lg\lg (w.m/w.s)$ does not increase.
        \item If the loser node $x$ is temporary, its new rank is at most $\lg\lg n$.
    \end{itemize}

    No other node can have its size or mass modified during a {\sc decrease-key} operation.
    Therefore, only $x$, the loser node of the decrease-key link, can have its rank increased.
    By the assumption of the non-negativity and increasing property of $f$,
    \cref{thm:fn-decrease-key} then holds.
\end{proof}

\begin{lemma}[Generalization of \cref{thm:insert-to-delete-min}]
    \label{thm:fn-insert-to-delete-min}
    Given any function $f$ and non-negative number $M$ such that $f(0) = 0$ and $0\leq f(\lg x_1) - f(\lg x_2)\leq M(x_1 - x_2)$ for all $0\leq x_2 \leq x_1$,
    the sum of increases in $f(r)$-composite rank caused by {\sc insert}/{\sc meld} is at most $M\lg n + 2M$ per {\sc delete-min}.
\end{lemma}

\begin{proof}
An {\sc insert} or {\sc meld} operation increases the $f(r)$-composite rank of the loser $v$ only when the link is a real link,
by $f(v.r)\leq f(\lg\lg n)$,
which means that the sum of the $f(r)$-composite rank increases is at most $f(\lg\lg n)$ per real meld link.
As $0\leq f(\lg\lg(n + 1)) - f(\lg\lg n)\leq M(\lg(n + 1) - \lg n)\leq 2M/(n+1)$,
by \cref{thm:fn-insert-to-delete-min-lemma}, the bound is at most $f(\lg\lg n) + 2M$ per {\sc delete-min}.
With $f(r) = r$ and $M = 1.5$, this immediately gives \cref{thm:insert-to-delete-min}.
In general instances, $f(\lg\lg n)\leq M(\lg n - 0) + f(0) = M\lg n$,
which gives \cref{thm:fn-insert-to-delete-min}.
\end{proof}

\begin{lemma}[Generalization of \cref{thm:pairing-node-rank-increase}]
    \label{thm:fn-pairing-node-rank-increase}
    Given any non-negative function $f$ and number $M$ such that $0\leq f(\lg x_1) - f(\lg x_2)\leq M(x_1 - x_2)$ for all $0\leq x_2\leq x_1$, the sum of increases in $f(r)$-composite rank of all temporary nodes in a pairing pass is at most $M\lg n$.
\end{lemma}

\begin{proof}
    During the linkage of a pairing link $uv$, only the rank of $v$ can increase, only during the step-up process.
    If $v$ is stepped up in front of $u$,
    then the mass of $v$ is increased from $v.m$ to $u.m$, and the size of $v$ is not changed in the step-up.
    Hence, the increase in the $f(r)$-composite rank of $v$ in this step-up is $f(\lg\lg (u.m/v.s)) -f(\lg\lg (v.m/v.s))$,
    which is at most $M(\lg (u.m/v.s) - \lg (v.m/v.s))\leq M(\lg u.m - \lg v.m)$.
    Adding this term for all step-ups of the current pairing pass telescopes up to $M\lg n$, which gives \cref{thm:fn-pairing-node-rank-increase}.
\end{proof}

Now we analyze the behavior of the assembly passes.
The right links during the assembly pass of a {\sc delete-min} create a single path in the tree produced by the {\sc delete-min}. We call this the \emph{right assembly path}.
We use $v_kv_{k - 1}\cdots v_2v_1$ to denote a right assembly path or its subpath,
with $v_i$ as the parent of $v_{i - 1}$ just after the {\sc delete-min} for $2\leq i\leq k$.
The assembly path consists of maximal subpaths of real links separated by maximal
subpaths of phantom links.
We call a maximal subpath of real links on the assembly path a
\emph{real subpath}.

As in the pairing passes, a node can have its rank increased only if it loses a right assembly link.
Thus, to calculate the sum of node rank increases, we only need to calculate the increase in node ranks on the right assembly path.

Given a real subpath $v_k\cdots v_1$ of the right assembly path, we use the unprimed variables $v_i.s, v_i.m, v_i.r$ to denote the size, mass, and rank of $v_i$ just before the assembly pass, while we use primed variables $v_i.s', v_i.m', v_i.r'$ to denote these quantities just after the assembly pass.

\begin{lemma}[Generalization of \cref{thm:assembly-node-rank-increase-lemma}]
    \label{thm:fn-assembly-node-rank-increase-lemma}
    Given any function $f$ and number $M$ such that $f(0) = 0$ and $0\leq f(\lg x_1) - f(\lg x_2)\leq M(x_1 - x_2)$ for all $0\leq x_2\leq x_1$, among the nodes with rank increased during this assembly pass on a real subpath $v_k\cdots v_1$, the sum of their $f(r)$-composite rank cannot exceed any of the following 2 quantities:
    \begin{enumerate}
    \item $M\lg v_k.s'$;
    \item $\max(M\lg v_k.s' - M\lg v_1.m, 0) + f(\lg\lg n)$.
    \end{enumerate}
\end{lemma}

\begin{proof}
    Consider a real subpath $v_k\cdots v_1$.
    Because $v_k\cdots v_1$ is a real subpath,
    $v_{i + 1}.s' > v_i.m'\geq v_i.s'$ for $1\leq i < k$, and $v_k.r' = 0$. Given any integer $\tau$ with $1\leq \tau\leq k$, the sum of $f(r)$-composite rank of $v_\tau, v_{\tau + 1} \cdots, v_k$ after the assembly pass is at most
    \begin{equation*}
        \sum_{i = \tau}^k f(v_i.r') = \sum_{i = \tau}^{k - 1} f(\lg\lg(v_i.m'/v_i.s'))\leq \sum_{i = \tau}^{k - 1} M(\lg(v_{i + 1}.s'/v_i.s') - 0)\leq M\lg v_k.s' - M\lg v_\tau.s'
    \end{equation*}

    Setting $\tau = 1$ gives that $M\lg v_k.s' - M\lg v_1.s'\leq M\lg v_k.s'$ is an upper bound on the sum of $f(r)$-composite ranks of all nodes in the real subpath $v_k\cdots v_1$, which is also an upper bound on the sum of increases in their $f(r)$-composite ranks.
    This gives the first part of \cref{thm:fn-assembly-node-rank-increase-lemma}.

    As $v_1.s' < v_2.s' < \cdots < v_k.s'$, there exists a threshold $\tau\geq 1$ such that $v_i.s' < v_1.m$ when $1\leq i < \tau$
    and $v_i.s'\geq v_1.m$ when $i\geq \tau$.

    We claim that $v_i$ cannot have its rank increased during this assembly pass when $1\leq i < \tau - 1$.
    $v_1$ is at or to the right of $v_i$ on the root list just before the assembly pass; therefore, $v_1.m \leq v_i.m$.
    If $1\leq i < \tau - 1$, then $v_i.m' < v_{i + 1}.s' \leq v_1.m \leq v_i.m$,
    which means the mass of $v_i$ decreased during this assembly pass.
    As no node can have its size decreased during any process, the decrease in the mass of $v_i$ implies that the rank of $v_i$ cannot increase.

    If $v_k.s' < v_1.m$, then $\tau > k$.
    Thus, no node can have its rank increased, which matches the second part of \cref{thm:fn-assembly-node-rank-increase-lemma}.

    In the case $v_k.s' \geq v_1.m$, the rank of $v_{\tau - 1}$ is increased by at most $\lg\lg n$,
    and the $f(r)$-composite rank of $v_{\tau - 1}$ is increased by at most $f(\lg\lg n)$,
    if $v_{\tau - 1}$ exists.
    Because $v_\tau.s' \geq v_1.m$,
    the sum of $f(r)$-composite ranks for all nodes in $\{v_i\}_{i = \tau}^k$ is at most $M\lg v_k.s' - M\lg v_\tau.s'\leq M\lg v_k.s' - M\lg v_1.m$,
    which is the upper bound on the sum of $f(r)$-composite rank increases in $\{v_i\}_{i = \tau}^k$.
    Hence, the second part of \cref{thm:fn-assembly-node-rank-increase-lemma} holds.
\end{proof}

\begin{lemma}[Generalization of \cref{thm:assembly-node-rank-increase}]
    \label{thm:fn-assembly-node-rank-increase}
    Given any function $f$ and number $M$ such that $f(0) = 0$, $0\leq f(\lg x_1) - f(\lg x_2)\leq M(x_1 - x_2)$ for all $0\leq x_2\leq x_1$, the sum of increases in $f(r)$-composite rank of all temporary nodes during the assembly pass is at most $f(\lg\lg n)$ per {\sc decrease-key} plus $M\lg n + 2M$ per {\sc delete-min}.
\end{lemma}

\begin{proof}
    In an assembly pass, denote $u_0, \cdots, u_k$ as the roots of all real subpaths on the right assembly path, from bottom to top, and $w_0, \cdots, w_k$ as the leaves of these subpaths.
    Note that $k$ is at most the number of k-links on the right assembly path.

    By \cref{thm:fn-assembly-node-rank-increase-lemma},
    the sum of $f(r)$-composite rank increases on the real subpath rooted at $u_0$ is at most $M\lg u_0.s'$;
    the sum of $f(r)$-composite rank increases on the real subpath rooted at $u_i$ is at most $\max(M\lg u_i.s' - M\lg w_i.m, 0) + f(\lg\lg n)$ for the real subpath rooted at $u_i$ when $i\geq 1$.
    Note that $\max_{j = 0}^{i - 1}u_j.s' < w_i.m$ always holds, which implies $\max(M\lg u_i.s' - M\lg w_i.m, 0)\leq M(\max_{j = 0}^i\lg u_j.s' - \max_{j = 0}^{i - 1}\lg u_j.s')$. Therefore, the sum of $f(r)$-composite rank increases on the entire right assembly path is at most
    \begin{equation*}
        M\lg u_0.s' + \sum_{i = 1}^k\left(\max(M\lg u_i.s' - M\lg w_i.m, 0\right) + f(\lg\lg n))\leq kf(\lg\lg n) + \max_{i = 0}^k M\lg u_i.s'
    \end{equation*}

    As $u_0, \cdots, u_{k - 1}$ are temporary nodes that lose phantom links,  $k$ is at most the number of k-links lost by temporary nodes on the current right assembly path.
    Hence, summing the above term over all {\sc delete-min} operations is at most $f(\lg\lg n)$ per k-link plus $M\lg n$ per {\sc delete-min}.
    As $f(\lg\lg(n + 1)) - f(\lg\lg n)\leq M(\lg(n + 1) - \lg n)\leq 2M/(n+1)$,
    by \cref{thm:fn-k-link-to-decrease-key-lemma},
    this bound is at most $f(\lg\lg n)$ per {\sc decrease-key} plus $M\lg n + 2M$ per {\sc delete-min},
    which gives \cref{thm:fn-assembly-node-rank-increase}.
\end{proof}

\begin{proof}[Proof of \cref{thm:fn-node-rank-increase-decrease}]
    Combine \cref{thm:fn-insert-to-delete-min}, \cref{thm:fn-decrease-key}, \cref{thm:fn-pairing-node-rank-increase} with \cref{thm:fn-assembly-node-rank-increase}.
\end{proof}

\begin{lemma}[Generalization of \cref{thm:assembly-node-rank-increase-large}]
    \label{thm:fn-assembly-node-rank-increase-large}
    Given any function $f$ and number $M$ such that $f(0) = 0$ and $0\leq f(\lg x_1) - f(\lg x_2)\leq M(x_1 - x_2)$ for all $0\leq x_2\leq x_1$, in an assembly pass,
    the sum of $f(r)$-composite ranks in all large-sized nodes is at most $M$ per assembly k-link in this {\sc delete-min} plus $M\lg n$.
\end{lemma}

\begin{proof}
    Given a real subpath $v_k\cdots v_1$, let $\tau$ be the integer threshold between large-sized and small-sized nodes, i.e., $v_i.s' < v_1.m/2$ iff $i < \tau$. If there are large-sized nodes, then the sum of $f(r)$-composite ranks of $v_\tau, v_{\tau + 1}, \cdots, v_k$ telescopes up to $M\lg v_k.s' - M\lg v_\tau.s'\leq M\max(\lg v_k.s' -   \lg (v_1.m/2), 0)$.
    This is also an upper bound in the case where there are no large-sized nodes.

    Given a right assembly path, denote the roots of its subpaths by $u_0, \cdots, u_k$ in the bottom-up order, and $w_0, \cdots, w_k$ as their leaves.
    The sum of $f(r)$-composite ranks of large-sized nodes on the real subpath from $u_0$ to $w_0$ is at most $M\max(\lg u_0.s' - \lg(w_0.m/2), 0)\leq M\lg u_0.s'\leq M\lg w_1.m$.
    For all $i = 1, 2, \cdots, k$, the sum of $f(r)$-composite ranks of large-sized nodes on the real subpath from $u_i$ to $w_i$ is at most $M\max(\lg u_i.s' - \lg(w_i.m/2), 0)\leq M\lg w_{i + 1}.m - M\lg w_i.m + M$, where we additionally define $w_{k + 1}.m$ as $n$, an upper bound on both $u_i.s'$ and $w_i.m$.
    Thus, the total $f(r)$-composite rank over all real subpaths on this right assembly path telescopes to at most $M\lg n + kM$,
    where $k$ is the number of real subpaths on the right assembly path minus 1.
    As $u_0, \cdots, u_{k - 1}$ are temporary nodes that lose phantom links,  $k$ is at most the number of k-links lost by temporary nodes on the current right assembly path, which gives \cref{thm:fn-assembly-node-rank-increase-large}.
\end{proof}

\section{Supplementary Proofs of Group Properties.}
\label{sec:group-properties-supplementary}

\subsection{Proof of \texorpdfstring{\cref{thm:temporary-has-group}}{Lemma 3.1}.}
    We first prove a stronger claim that implies \cref{thm:temporary-has-group}:
    All real assembly children have a group,
    and \cref{thm:temporary-has-group} holds.
    We prove by induction.
    \begin{itemize}
        \item Initially, there are no assembly links in the heap. All operations other than {\sc delete-min} do not introduce any assembly links,
        and do not remove any existing losers of real assembly links from their group.

        We now make the inductive hypothesis that the statement is true before a {\sc delete-min} operation. We aim to prove that the statement remains true during, and just after this {\sc delete-min}.
        \item If $v$ is a temporary root just after the root removal, and is not a real assembly child just before a {\sc delete-min},
        then the former link lost by $v$ is a non-assembly link; thus, the group of $v$ is assigned by either rule \ref{item:rule-create} or rule \ref{item:rule-chunk} during the {\sc delete-min} just before the pairing pass.

        If $v$ is a real assembly child just before the {\sc delete-min}, by the inductive hypothesis, it has a group, and by rule \ref{item:rule-inherit} its group information is unchanged.

        During the {\sc delete-min}, if a node on the root list is temporary, then its former link to the deleted node is real.
        Whether this former link is an assembly link or not, the above analysis guarantees that it belongs to a group just before the pairing pass.
        Hence, the second half of the claim is proved.
        \item If $v$ is a real assembly child just after the {\sc delete-min}, then $v$ is grouped at the beginning of this {\sc delete-min}, and $v$ is not removed from its group during this {\sc delete-min} because it matches none of the group removal rules: 1) $v$ is a child of another node; 2) $v$ loses an assembly link; 3) $v$ loses a real link; 4) $v$ is a temporary node.
    \end{itemize}
    Hence, the inductive hypothesis is true throughout the entire sequence of operations; thus, \cref{thm:temporary-has-group} is always true.

\subsection{Proof of \texorpdfstring{\cref{thm:group-property}}{Lemma 3.2}.}
    We formally write the lemma as:

    \emph{
    During any pairing pass, if $v$ and $w$ are two distinct nodes from the same group,
    and $v$ is to the right of $w$ when the group is created,
    then:
    \begin{enumerate}
    \item If either $v$ or $w$ is on the root list, then both $v$ and $w$ are on the root list.
    \item $v$ is always to the right of $w$ when they are on the root list;
    \item all nodes between $v$ and $w$ are in the same group as $v$ and $w$ when $v$ and $w$ are on the root list.
    \end{enumerate}
    }

    We prove by induction.
    When a group is first assigned, the assignment rules guarantee continuity of the group members.
    Suppose just before a pairing pass,
    node $v$ and node $w$ belong to the same group,
    and either $v$ or $w$ is on the root list.
    If the group containing $v$ and $w$ is created during this {\sc delete-min}, then by definition every group member is on the root list; if the group is not created during this {\sc delete-min}, then we make the inductive hypothesis that \cref{thm:group-property} holds for all previous {\sc delete-min} operations.
        Then, during the last {\sc delete-min} operation in which either $v$ or $w$ is on the root list just before the pairing pass:
        \begin{itemize}
            \item $v$ and $w$ must remain on the root list just after the pairing pass; otherwise, they lose a pairing link and thus are removed from the group by removal rule \ref{item:removal-rule-pairing}.
            \item $v$ is still to the right of $w$ just after that pairing pass, because pairing passes do not change the order of nodes on the root list.
            \item All nodes between $v$ and $w$ are still in the same group just after the pairing pass,
            because pairing passes do not remove any node on the root list from its group,
            and do not change the order of nodes on the root list.
            \item There exists a node $u$,
            such that the nodes between $v$ and $w$ (inclusive) sequentially lose assembly links to $u$ from right to left.

            Denote $V$ as the sequence of nodes between $v$ and $w$ (inclusive) just after the last pairing pass.
            We now prove that no node in $V$ won assembly links within this {\sc delete-min} operation.
            By the inductive hypothesis,
            $V$ is between $v$ and $w$ when their group is first created, and they are assigned the same group.
            Therefore, all nodes in $V$, excluding $v$, used assignment rule \ref{item:rule-chunk}.
            Therefore, no node in $V$ other than $v$ matches rule \ref{item:rule-chunk-duplicate}; thus, no node in $V$ matches rule \ref{item:rule-singleton-chain}.
            Because nodes in $V$ still belong to their current group
just after the last pairing pass, every link they have lost since joining it is an assembly
d-link: losing a pairing link invokes removal rule~\ref{item:removal-rule-pairing}, losing a k-link or f-link invokes
removal rule~\ref{item:removal-rule-decrease-key}, and before a node can lose a meld or decrease-key d-link, it must first
become a root supplied to that operation, either by finishing a delete-min as the heap
root (invoking removal rule~\ref{item:removal-rule-root}) or by a decrease-key cut of its former k-link (which has
already invoked removal rule~\ref{item:removal-rule-decrease-key}).
            If some nodes in $V$ win an assembly link in the last {\sc delete-min} operation,
            then:
            \begin{itemize}
                \item if one of these assembly winners is temporary, then it should match assignment rule \ref{item:rule-singleton-chain} when its group is assigned,
                which contradicts the fact that no node in $V$ matches rule \ref{item:rule-singleton-chain};
                \item if $w$ is permanent and $w$ is one of the assembly winners,
                then $w$ is removed from the group by rule \ref{item:removal-rule-win-assembly},
                which violates the initial assumption that $w$ is still in this group during the current {\sc delete-min}.
                \item if $w$ is not one of these assembly winners and all these assembly winners are permanent, then $w$ must lose its assembly link to a permanent node.
                As links won by permanent nodes are either k-links or f-links,
                $w$ is removed from its group by rule \ref{item:removal-rule-decrease-key}, which also violates the initial assumption that $w$ is still in this group during the current {\sc delete-min}.
            \end{itemize}
            Therefore, no node in $V$ wins an assembly link in the last {\sc delete-min}.
            By the process of the assembly pass,
            they all lose the assembly link to the same node,
            in the order from right to left,
            i.e., $v$, nodes between $v$ and $w$ (exclusive), $w$.
            We denote their common assembly parent as $u$.
            \item \cref{thm:group-property} holds for the current {\sc delete-min}:
            \begin{enumerate}
            \item links $uv$ and $uw$ must be d-links; otherwise, $v$ or $w$ would be removed from its group by rule \ref{item:removal-rule-decrease-key}.
            Therefore, $uv$ and $uw$ can only be cut by {\sc delete-min}, by deleting $u$.
            As the current {\sc delete-min} is the first {\sc delete-min} during which either $v$ or $w$ is on the root list,
            $uv$ or $uw$ must be cut in the current {\sc delete-min}; thus, the current {\sc delete-min} deletes $u$.
            Therefore, $uv$ and $uw$ are both cut, which means that both $v$ and $w$ are on the root list in the current {\sc delete-min} just before the pairing pass.

            \item $v$ is to the right of $w$, because the linkage of $uv$ is before $uw$.
            \item All nodes between $v$ and $w$ are in the same group as $v$ and $w$,
            because these nodes are in the desired group just before losing the assembly link to $u$, they did not win any assembly links in the last assembly pass,
            and they all lost d-links as these links are cut by the current {\sc delete-min},
            which means that they are not removed from their group by any removal rule.
            \end{enumerate}
        \end{itemize}

    Hence, by induction, \cref{thm:group-property} always holds.
\section{Proof of \texorpdfstring{\cref{thm:inner-u-v-shift}}{Lemma 5.4}.}
\label{sec:u-v-shift}
    We set $b$ as a non-negative integer, whose value we will determine later.
    Besides the normal node and link ranks,
    we also use a generalized rank with $f(r) = \max(r - b, 0)$ and $M = 2/2^b$ in this proof.
    This is exactly the \emph{$b$-reduced rank} of \cite{SinnamonT25}.

    We first select the real inner links with positive $v$-shifts, and bound the sum of $v$-shifts of all selected real inner links.
Suppose link $vw$ is a real inner pass-$i$ link that has a non-negative $v$-shift.
Then $vw$ is the only pass-$i$ pairing link won by node $v$,
as $v$ wins only one pairing link in a pairing pass.
The $v$-shift of $vw$ is $v.r_{uv} - v.r_{vw}'$.
Given any non-negative number $b$,
$v.r_{uv} - v.r_{vw}'\leq (\max(v.r_{uv} - b, 0) - \max(v.r_{vw}' - b, 0)) + b$.
For each pass-$i$, we select a $b_i$ and first partially pay $\max(v.r_{uv} - b_i, 0) - \max(v.r_{vw}' - b_i, 0)$ credits for all selected inner pass-$i$ links, leaving $b_i$ per real inner pass-$i$ link.
This term represents the decrease in $b$-reduced rank between the moment just before $uv$ is linked and the moment just after $vw$ is linked; thus, we charge the prepaid credits to all decreases in the $b$-reduced rank of $v$ between the linkage time of $uv$ and $vw$.
For any given positive integer $i$, every decrease in the $b$-reduced rank of a node contributes to at most one inner pass-$i$ link (the pass-$i$ link won by the node next); thus, the sum of prepaid credits of all pass-$i$ links is at most the sum of $b$-reduced rank decreases of all temporary nodes,
which is at most $2\max(\lg\lg n - b_i, 0)$ per {\sc decrease-key} plus $6/2^{b_i}\cdot \lg n + 8/2^{b_i}$ per {\sc delete-min}.

For $1\leq i\leq 5$, we set $b_i = 0$.
Thus, the sum of $v$-shifts of real inner links of pass-1 through pass-5 is at most $10\lg\lg n$ per {\sc decrease-key} plus $30\lg n + 40$ per {\sc delete-min}.

When $i \geq 6$, we set $b_i = 2^{\lfloor (i-6)/2\rfloor}$.
Thus, the prepaid credits for $v$-shifts charge every {\sc decrease-key} by at most
\begin{equation*}
\sum_{i=6}^\infty2\max(\lg\lg n - 2^{\lfloor (i-6)/2\rfloor}, 0) = 4\sum_{c = 0}^\infty \max(\lg\lg n - 2^c, 0)\leq 4\lg\lg n(\lg\lg\lg n + 1)
\end{equation*}
and charge every {\sc delete-min} by at most
\begin{equation*}
    \sum_{i = 6}^\infty 6/2^{2^{\lfloor (i-6)/2\rfloor}}\lg n + 8/2^{2^{\lfloor (i-6)/2\rfloor}}\leq 2\sum_{c = 1}^\infty(6/2^c\lg n + 8/2^c) = 12\lg n + 16
\end{equation*}

Denote $k$ as the total number of inner links, and $k_i$ as the number of pass-$i$ inner links.
By \cref{thm:exponential-decay-new} and summation over all groups, $\sum_{j = i}^\infty k_j\leq k/2^{i-1}$.
The total remaining credit, $b_i$ per pass-$i$ link, is then bounded by
\[
\sum_{i = 1}^\infty b_ik_i = \sum_{i = 6}^\infty 2^{\lfloor (i-6)/2\rfloor}\cdot k_i = \sum_{i = 6}^\infty k_i + \sum_{c = 1}^\infty (2^c - 2^{c - 1})\sum_{i = 2c + 6}^\infty k_i\leq k/2^5 + \sum_{c = 1}^\infty 2^{c-1}\cdot k/2^{2c + 5} = 3k/64
\]

Adding the bound over prepaid credits and extra credits gives the bound on $v$-shifts.
The proof of the bound on $u$-shifts is almost the same.
As the $u$-shift of a link is $u.r_{uw}' - u.r_{uv}'\leq \max(u.r_{uw}' - b, 0) - \max(u.r_{uv}' - b, 0) + b$,
the prepaid credits $\max(u.r_{uw}' - b, 0) - \max(u.r_{uv}' - b, 0)$ are at most the sum of all increases and decreases in $b$-reduced ranks between link $uv$ and link $uw$,
thus are at most twice the bound of the prepaid credits on $b$-reduced ranks for $v$-shifts.
The amount of extra credits for $u$-shifts has the same upper bound as that of $v$-shifts.

Therefore, the sum of all non-negative $u$-shifts and non-negative $v$-shifts of all real inner links is at most $12\lg\lg n\lg\lg\lg n + 42\lg\lg n$ per {\sc decrease-key} plus $126\lg n + 168$ per {\sc delete-min} plus $3/32$ per inner link, which gives \cref{thm:inner-u-v-shift}.

\end{document}